\documentclass[letterpaper]{article} 
\usepackage[preprint]{aaai2027}  
\usepackage[hyphens]{url}  
\usepackage{graphicx} 
\usepackage{natbib}  
\usepackage{caption} 
\DeclareCaptionStyle{ruled}{labelfont=normalfont,labelsep=colon,strut=off} 

\usepackage{booktabs}

\usepackage{algorithm}
\usepackage{algorithmic}

\usepackage{newfloat}
\usepackage{listings}

\floatstyle{ruled}
\newfloat{listing}{tb}{lst}{}
\floatname{listing}{Listing}

\newtheorem{corollary}{Corollary}
\newtheorem{proposition}{Proposition}
\providecommand{\text}[1]{\mathchoice{\hbox{#1}}{\hbox{#1}}{\hbox{\footnotesize #1}}{\hbox{\footnotesize #1}}}
\providecommand{\operatorname}[1]{\mathop{\mathrm{#1}}\nolimits}
\providecommand{\mathbb}[1]{\mathbf{#1}}
\providecommand{\boxed}[1]{\fbox{$\displaystyle #1$}}
\providecommand{\varnothing}{\emptyset}
\providecommand{\tfrac}[2]{{\textstyle\frac{#1}{#2}}}

\title{SPADE: Budgeted Cross-Modal Retrieval for Raman-Guided Discovery of Two-Dimensional Crystals}
\author{
    Xiangwen Wang\textsuperscript{\rm 1}\corresponding,
    Ziwei Wang\textsuperscript{\rm 1},
    Ronghui Mu\textsuperscript{\rm 2},
    Qian Yang\textsuperscript{\rm 1}\corresponding
}
\affiliations{
    \textsuperscript{\rm 1}Department of Physics, Imperial College London, London, UK\\
    \textsuperscript{\rm 2}Department of Computer Science, University of Exeter, Exeter, UK\\
    \{xiangwen.wang, z.wang3, qian.yang\}@imperial.ac.uk,
    r.mu2@exeter.ac.uk
}

\begin{document}

\maketitle

\begin{abstract}
Raman spectra can serve as experimental queries for retrieving candidate crystal structures, but conventional approaches typically predict a continuous spectrum from structure and then match candidates in the predicted spectral space. On our 2D-crystal benchmark, Raman-matching reward is weakly localized in structure space: high-reward candidates are sparse, and the most structurally similar candidates perform only slightly above the dataset-wide baseline. This motivates preserving a global cross-modal retrieval prior.
We introduce SPADE, a unified framework that combines multi-positive structure--Raman retrieval, learned query-level valuation, reference-guided candidate reranking, and coverage-guided shared-cache acquisition. SPADE retrieves a valid Raman match within the top 10 for $49\%$ of answerable held-out queries, compared with $31.7\%$ for the strongest adapted contrastive baseline. Under query-conditioned discovery, its learned allocator improves the number of resolved queries by up to $3.3\times$ over round-robin allocation. Under reusable spectrum acquisition, predicted-count greedy improves shared-cache discovery by $23.2\%$ over random selection at a tight budget and outperforms all evaluated deployable acquisition baselines.
Overall, SPADE unifies direct Raman-conditioned retrieval, adaptive verification, and reusable spectrum acquisition across many queries.
\end{abstract}

 \begin{links}
     \link{Code}{https://github.com/Xiangwen-Wang/Raman_project}
 \end{links}

\section{Introduction}

Raman spectroscopy provides a fast, broadly accessible, and widely deployed vibrational fingerprint of a material \cite{orlando2021comprehensive}. Each crystalline compound produces a characteristic set of Raman-active peaks, enabling known phases and polymorphs to be identified by matching an acquired spectrum against reference spectra \cite{bedoya2017dft,bhattacharya2022deep}. This motivates the inverse problem of retrieving crystal structures that realize a target Raman fingerprint, effectively turning a benchtop Raman spectrometer into a search engine over materials space. The two modalities are highly asymmetric in acquisition cost: crystal structures are available at scale through existing experimental and computational databases and can be further generated computationally \cite{kirklin2015open,haastrup2018computational,wei2026symmetry}, whereas obtaining their corresponding Raman responses generally requires measurements on synthesized samples or computationally demanding first-principles calculations \cite{bagheri2023high, wang2022bridging}.

Learning the mapping from crystal structures to spectroscopic responses has predominantly been formulated as a forward-prediction problem. Similar forward-learning paradigms have been adopted for electronic densities of states, X-ray absorption spectra, mass spectra, NMR spectra, and other spectroscopic observables, using graph neural networks, transformers, vision transformers, and related structure-aware encoders
\cite{mishchenko2026deep, hsu2026accurate,zhan2025graph,hung2024universal}. Despite architectural differences, prediction-based candidate matching relies on learned structure representations that preserve ranking-relevant spectral relationships. Such transfer is most plausible when target properties are governed by recurring structural motifs \cite{wang2026discovery}.

Crystalline Raman spectroscopy presents a different physical setting. It is a standard result of lattice dynamics that first-order Raman peaks arise from symmetry-allowed phonon normal modes determined by the mass-weighted dynamical matrix
\cite{loudon1964raman,baroni2001phonons}. These modes are collective excitations of the periodic lattice and depend jointly on atomic masses, interatomic force constants, crystal symmetry, and lattice organization \cite{rousseau1981normal}. Unlike molecular spectra dominated by localized functional-group vibrations, crystalline Raman spectra need not admit a stable decomposition into transferable local structural contributions, although identifiable near-local modes occur in some crystals. Small structural or symmetry changes may shift, split, mix, activate, suppress, or reorder multiple modes \cite{angel2019stress}. Consequently, structural similarity does not imply similar Raman peak patterns.

Motivated by this physical picture, we examine reward transfer in our two-dimensional crystal discovery task and observe limited transfer among candidates with similar embeddings. High-agreement candidates are sparse, while candidates with similar embeddings typically receive rewards close to the pool base rate. The resulting reward field is therefore \emph{spike-like} in the evaluated candidate representation spaces, limiting the target-directed information provided by low-reward observations before a strong match or informative near-miss is found.
This reward geometry changes both the learning objective and the discovery strategy. Rather than treating candidate discovery as full-spectrum reconstruction followed by matching, we learn global query--candidate rankings from limited Raman supervision and allocate a finite verification budget across unresolved queries. This diagnosis motivates preserving a strong cross-modal retrieval prior while placing adaptivity in query-level budget allocation and informative reference-guided candidate targeting.

We introduce \textbf{SPADE} (\emph{Spike-Aware Discovery}),
a sequential framework for exploring large crystal
libraries to identify candidates with target Raman
fingerprints under limited DFT evaluation budgets.
Our contributions are:

\begin{itemize}
\item \textbf{Cross-modal Raman--structure retrieval.}
We formulate Raman-guided crystal discovery as direct retrieval and develop a multi-positive retriever that ranks multiple structures matching the same target peak pattern.
\item \textbf{Reward-geometry diagnosis for 2D crystal materials.}
We show that Raman-matching reward transfers weakly among structurally similar candidates, motivating global retrieval over local exploration.
\item \textbf{Cost-aware budgeted discovery.}
We distinguish query-conditioned verification from reusable spectrum acquisition and formulate them as query allocation and complementary coverage problems, respectively.
\item \textbf{Deployable policies for both cost regimes.}
SPADE combines learned budget allocation and reference-guided targeting for query-conditioned verification with predicted-count greedy for reusable multi-query acquisition.
\end{itemize}

\section{Related Work}

\paragraph{Structure-to-spectrum prediction.}
In molecular systems, traceable Raman signatures from characteristic functional groups have motivated direct structure-to-spectrum models, including Transformer--GNN translation between spectra and SMILES \cite{hu2025deep} and fingerprint-augmented GINE regression with auxiliary peak-count prediction \cite{sorrentino2026mol2raman}.
Direct crystal-to-Raman learning remains limited. Abel et al. discretized Raman spectra over $50$--$1000$~cm$^{-1}$ into 200 bins and used ALIGNN for bin-wise spectral regression \cite{abel2026ramangpt}. Other learning-based studies have primarily targeted phonon spectra \cite{nguyen2022predicting} or accelerated Raman simulations through learned interatomic potentials and polarizabilities \cite{lazzaroni2026investigating}.

\paragraph{Inverse spectroscopy.}
Learning-based inverse spectroscopy has been explored through spectral classification for crystal phase identification \cite{bhattacharya2022deep}, direct molecular structure prediction from infrared spectra \cite{alberts2024leveraging}, and cross-modal retrieval that aligns vibrational spectra with molecular structures \cite{rocabert2025multi}.
SPADE instead targets multi-positive retrieval of Raman-compatible crystals under limited verification budgets.

\paragraph{Budgeted search and materials discovery.}
Prior work has formulated materials discovery as sequential selection under limited experimental or computational budgets \cite{lookman2019active}. Oftelie et al. combined Gaussian process (GP) surrogates with expected improvement to identify optimal layered heterostructures \cite{bassman2018active}. Jiang et al. developed a nonmyopic active-search method that maximizes positive discoveries under a fixed labeling budget \cite{jiang2017efficient}. Chitturi et al. encoded complex materials targets as user-defined algorithms and used sequential acquisition to find satisfying candidates \cite{chitturi2024targeted}.

\section{Method: Spike-Aware Discovery (SPADE)}
\begin{figure*}[t]
\centering
\includegraphics[width=0.95\textwidth]{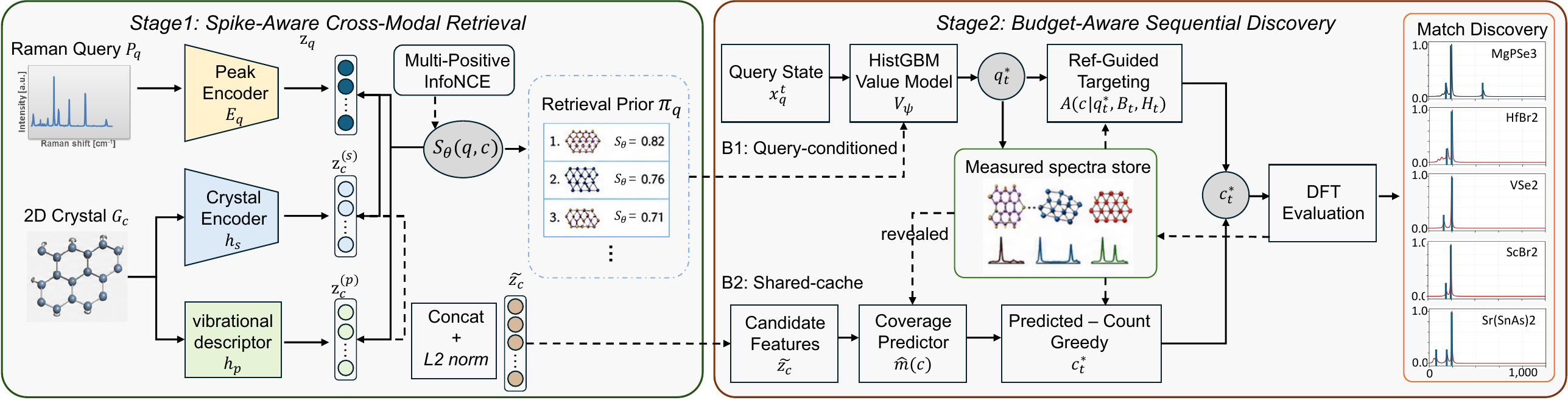}
\caption{\textbf{SPADE framework.}
Stage~1 performs cross-modal retrieval, while Stage~2 supports query-conditioned allocation and shared-spectrum acquisition under limited budgets.}
\label{fig:spade}
\end{figure*}

\subsection{Preliminaries}

\paragraph{Task.}
Given a library $\mathcal L=\{G_c\}$ of candidate crystal structures and a Raman query $P_q=\{\nu_1,\ldots,\nu_n\}$, we seek candidates whose acquired peak sets $P_c$ match the query.

We focus on peak alignment because peak positions are more stable across measurement and computational protocols than intensities, which depend strongly on polarization, excitation wavelength, crystal orientation, geometry, and simulation settings \cite{rousseau1981normal}. Comparisons with full-spectrum matching and peak-extraction settings are given in Appendix~A. 

\textbf{Task A (Retrieval).}
Given a Raman query, rank candidates in a structure library so that valid peak matches appear as early as possible.

\textbf{Task B (Budgeted Discovery).}
Given a budget, the goal is to maximize the number of resolved queries. \textbf{B1} considers query-conditioned search, where each evaluation advances one query-conditioned search trajectory. When multiple such searches are considered jointly, the budget must also be allocated across unresolved queries. \textbf{B2} extends this setting to reusable spectrum acquisition, where each computed candidate spectrum is cached and evaluated against all queries, turning candidate selection into a complementary cross-query coverage problem.

\paragraph{Metrics.}
Peak agreement is a one-to-one \emph{soft peak-F1} score. Query and candidate peaks are greedily matched nearest-first within a frequency-dependent tolerance $\delta(\nu)$, and each pair $(i,j)$ contributes a Gaussian soft weight
\[
w_{ij}=\exp\!\Big(\!-\tfrac{(\nu_i-\nu_j)^2}{2\sigma(\nu_i)^2}\Big)\,\mathbf 1
\big[\,|\nu_i-\nu_j|\le\delta(\nu_i)\,\big].
\]
Let $W$ be the sum of $w_{ij}$ over all matched peak pairs. We define precision as $W/|P_c|$, recall as $W/|P_q|$, and $\mathrm{softF1}$ as their harmonic mean. A candidate is a valid match when $\mathrm{softF1}\ge\tau$, with $\tau=0.5$. Task~A is evaluated using hit@$k$, MRR, nDCG@$10$, and mAP over answerable queries. Task~B is evaluated by the number of queries resolved within a given budget. Under B1, resolution is determined from the query-conditioned evaluated set $\mathcal D_B(q)$; under B2, it is determined from the shared set $S_B$ of acquired candidate spectra. Full metric definitions are provided in Appendix~A.

\subsection{Reward Geometry and Design Implications}

We define the reward geometry that motivates SPADE's design and analyze a limiting case in which local surrogate propagation provides little target-directed information.

\paragraph{Local reward-transfer diagnostics.}
For query \(q\), let
\[
r_q(c)=\mathrm{softF1}(P_q,P_c).
\]
For this diagnostic, the query source is retained as a self-match $r_q(q)=1$, and $\mathcal S_k^q(c)$ denotes the $k$ candidates with the highest cosine similarity to $c$, excluding $c$ itself and the query source $q$. We define
\[
\beta_q
=
\frac{1}{|\mathcal S_k^q(q)|}
\sum_{c\in\mathcal S_k^q(q)} r_q(c),
\]
\[
\rho
=
\operatorname{Corr}_{q,c}
\left(
r_q(c),
\frac{1}{|\mathcal S_k^q(c)|}
\sum_{c'\in\mathcal S_k^q(c)} r_q(c')
\right).
\]

We describe a query--candidate pool as \emph{spike-like} when, for a typical query \(q\),
\[
r_q(q)=1\gg\beta_q,
\]
and high reward is concentrated on few candidates and only weakly shared among candidates with high representation similarity.

\paragraph{Implications for adaptive acquisition.}
Appendix~B analyzes an idealized isolated-spike limit in which all pre-hit rewards are equal after centering. The posterior mean of a local GP surrogate remains uninformative before a positive is observed, and both expected improvement and UCB reduce to variance-driven, geometry-only exploration.
This analysis is an explanatory limiting case. In particular, low empirical locality motivates but does not imply the ideal spike assumption, and the measured reward field retains nonzero background variation. We therefore evaluate the qualitative prediction directly on both a prospectively computed DFT calibration pool and a held-out labelled pool. The resulting evidence motivates preserving the global retrieval prior until an informative match or near-miss is observed.

\textbf{SPADE uses the decision sequence}
\[ 
\boxed{ \underbrace{s_\theta(q,c)}_{\text{cross-modal retrieval}} \rightarrow \underbrace{V_\psi(x_q^t)}_{\text{query valuation}} \rightarrow \underbrace{A(c\mid q,\mathcal B_t(q))} _{\text{candidate targeting}} } 
\]
Under shared-spectrum acquisition, candidate features instead support greedy selection by predicted cross-query coverage.

\subsection{Stage 1: Cross-Modal Retrieval}

Stage~1 learns a compatibility score $s_\theta(q,c)$ between a Raman peak query and a candidate crystal.

\paragraph{Encoders and retrieval score.}
The peak encoder maps $P_q$ to $v_q=E_q(P_q)$ using the warped-axis Gaussian representation described in Appendix~A. Each candidate has a frozen self-supervised structural embedding $h_s(G_c)$ from an ALIGNN encoder \cite{choudhary2021atomistic} and a deterministic
structure-derived vibrational descriptor $h_p(G_c)$. The descriptor captures bond stiffness, mass scales, coordination, symmetry, and mode-count information using only crystal structure and elemental attributes. Separate normalized projection heads give
\[
z_q^{(v)}=
\frac{f_q^{(v)}(v_q)}{\|f_q^{(v)}(v_q)\|_2},
\qquad
z_c^{(v)}=
\frac{f_c^{(v)}(h_v(G_c))}{\|f_c^{(v)}(h_v(G_c))\|_2},
\]
for $v\in\{s,p\}$. The retrieval score is
\[
s_\theta(q,c)
=
z_q^{(s)\top} z_c^{(s)}
+
z_q^{(p)\top} z_c^{(p)}.
\]
Fusing the two views at the feature level instead, through a single candidate head, is evaluated as an ablation in Appendix~E. For all downstream candidate-space operations, we use the fixed concatenated candidate representation
\[
\tilde z_c
=
\frac{\left[\,z_c^{(s)};z_c^{(p)}\,\right]}
{\bigl\|\left[\,z_c^{(s)};z_c^{(p)}\,\right]\bigr\|_2},
\]
whose cosine $\kappa(\tilde z_c,\tilde z_{c'})$ equals the mean of the two view-wise cosines. At inference, candidates are ranked according to
\[
\pi_q
=
\operatorname{argsort}_{c\in\mathcal L}
\bigl[-s_\theta(q,c)\bigr].
\]

\paragraph{Multi-positive supervision.}
Multiple crystals may realize the same target peak pattern. We define the positive set of query $q$ as
\[
\mathcal P_q
=
\left\{
c:
\mathrm{softF1}(P_q,P_c)\ge\tau
\right\}.
\]
During training, the query source is retained as a self-positive. With row-normalized targets
\[
\bar{\mathcal P}_{qc}
=
\frac{\mathbf 1\!\left[c\in\mathcal P_q\right]}
{\max\!\left(1,\ \sum_{c'\in\mathcal C}\mathbf 1\!\left[c'\in\mathcal P_q\right]\right)}
\]
for the row-normalized target distribution over a batch of queries $\mathcal Q$ and candidates
$\mathcal C$, the retrieval objective is the soft-target cross-entropy
\[
\mathcal L_{\mathrm{retrieval}}
=
-\frac{1}{|\mathcal Q|}
\sum_{q\in\mathcal Q}
\sum_{c\in\mathcal C}
\bar{\mathcal P}_{qc}
\log
\frac{
\exp\!\left(s_\theta(q,c)/\tau_{\mathrm{NCE}}\right)
}{
\sum_{c'\in\mathcal C}
\exp\!\left(s_\theta(q,c')/\tau_{\mathrm{NCE}}\right)
},
\]
which spreads the target mass evenly over the positives of each query rather than merging them
into a single aggregated positive. The deployed objective uses the query-to-candidate direction only.

\subsection{Stage 2: Budgeted Discovery}

\paragraph{B1: query-conditioned discovery.}
Under query-conditioned discovery, the budget limits the total number of query--candidate evaluations,
\[
\max_{\pi:\,\sum_{q}|\mathcal D_B(q)|\le B}
\sum_{q\in\mathcal Q}
\mathbf 1
\left[
\max_{c\in\mathcal D_B(q)}
r_q(c)\ge\tau
\right].
\]
Each unresolved query is summarized by static and dynamic features,
\[
x_q^t=\big[\,x_q^{\mathrm{static}},\ x_q^{\mathrm{dynamic},t}\,\big],
\]
where $x_q^{\mathrm{static}}$ collects the initial score curve, rank margins, and query features fixed at $t{=}0$, and $x_q^{\mathrm{dynamic},t}$ collects the evaluation count, observed rewards, best near-miss, and failure trajectory revealed during search. A gradient-boosted classifier predicts the probability that the next evaluation resolves the query,
\[
V_\psi(x_q^t)
\approx
\mathbb E[\Delta_q^{t+1}\mid x_q^t],
\]
where $\Delta_q^{t+1}=\mathbf 1[\text{the next evaluation resolves }q]$.
Reference-guided targeting reranks candidates using previously evaluated
references $\mathcal B_t(q)$ and their revealed rewards $r_q(b)$. The acquisition score is
\[
\begin{array}{@{}r@{}l@{}}
A\left(c\mid q,\mathcal B_t(q)\right)
={}&
\mathrm{pr}\big[s_\theta(q,c)\big]
\\
&{}+
\mathrm{pr}\!\Big[
\textstyle\sum_{b\in\mathcal B_t(q)}
\max\!\big(\kappa(\tilde z_c,\tilde z_b),0\big)\,r_q(b)
\Big].
\end{array}
\]
Here $\kappa$ is cosine similarity in the candidate space and
$\mathrm{pr}$ is percentile rank. Allocation selects
\[
q_t^\star=\arg\max_{q\in\mathcal Q_t}V_\psi(x_q^t)
\]
while following the fixed Stage~1 order within each query. Under an
equal per-query reference budget, targeting selects
\[
c_t^\star
=
\arg\max_{c\notin\mathcal D_t(q)}
A(c\mid q,\mathcal B_t(q)).
\]

\paragraph{B2: shared-cache discovery.}
Under shared-cache acquisition, each computed candidate spectrum is evaluated against all queries. The objective is therefore to select a set of candidates that resolves as many queries as possible,
\[
\max_{S\subseteq\mathcal L,\ |S|\le B}
\sum_{q\in\mathcal Q}
\mathbf 1
\left[
\max_{c\in S}
r_q(c)\ge\tau
\right].
\]
The unknown coverage count of candidate $c$ is
\[
m(c)=
\sum_{q\in\mathcal Q}
\mathbf 1\!\left[r_q(c)\ge\tau\right],
\] 
SPADE predicts it with a ridge model $\hat m_\omega(c)$ on the fixed candidate representation $\tilde z_c$. The predictor has no offline training data, so the first eight acquisitions are a cold start shared by all count-based policies: the first candidate is drawn at random and the pool order is followed until eight spectra have been revealed. Thereafter $\hat m_\omega$ is refit from scratch after every acquisition, using only the coverage counts revealed in the current pool, and the policy acquires
\[
c_t^\star
=
\arg\max_{c\in\mathcal L\setminus S_t}
\hat m_\omega(c).
\]
Acquiring $c_t^\star$ reveals its Raman spectrum and hence its coverage $m(c_t^\star)$ against all query peak sets. The candidate is added to the shared cache and selection continues until the budget is exhausted.

\begin{figure}[t]
\centering 
\includegraphics[width=0.95\columnwidth]{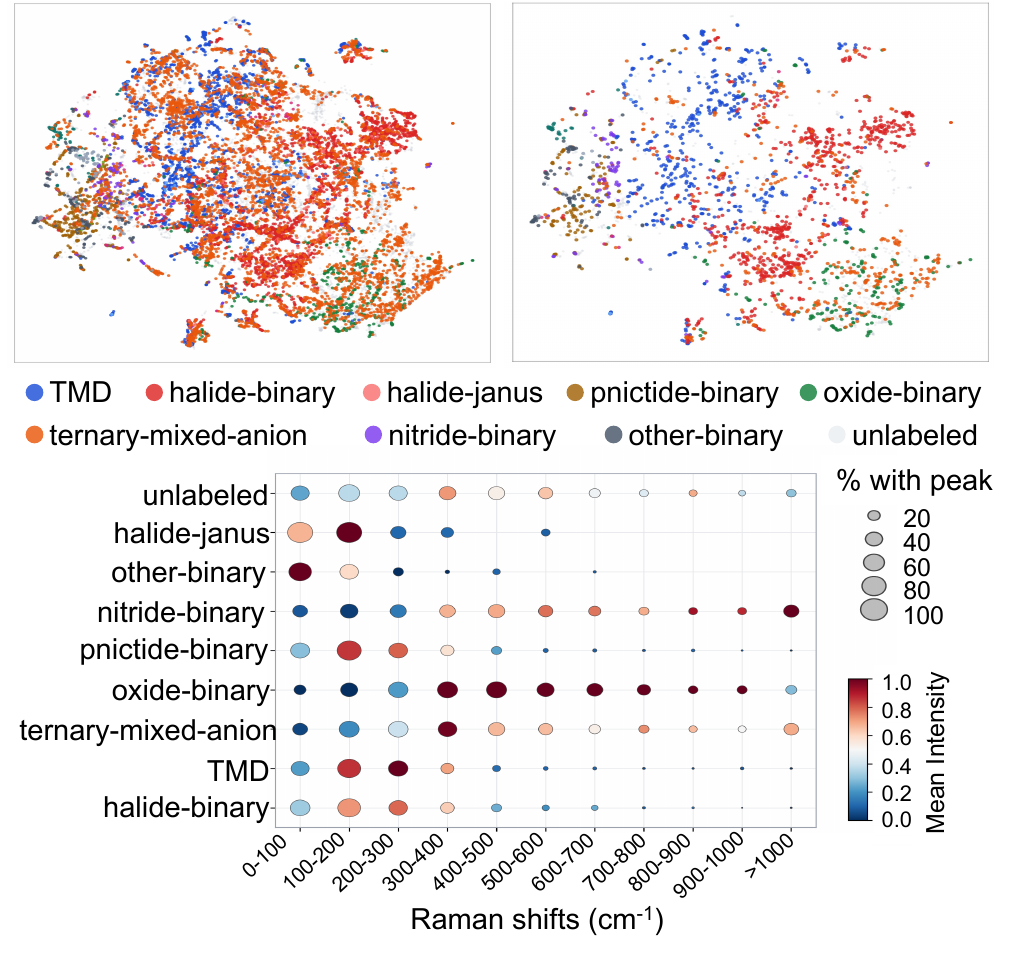} 
\caption{Dataset analysis. Top: structural embedding of the deployment universe $V_U$ and Raman-labelled subset $V_R$. Bottom: family-wise Raman-frequency distributions within $V_R$.}
\label{fig:dataset} 
\end{figure}

\section{Experiments}
\subsection{Experimental Setup}
\paragraph{Data universe.}
The deployment universe ($V_U$) contains 20,075 two-dimensional crystals compiled from two published datasets, Computational 2D Materials Database (C2DB) \cite{gjerding2021recent} and 2DMatPedia \cite{zhou20192dmatpedia}. Its Raman-labelled subset $V_R$ includes 3,201 structures with precomputed DFT spectra \cite{li2025high}. Figure~\ref{fig:dataset} summarizes the structural coverage of $V_R$ within $V_U$ and the Raman-frequency distributions across material families. 
For prospective diagnosis of pre-hit acquisition behaviour, we additionally compute Raman spectra for 100 unlabeled candidates using Quantum ESPRESSO \cite{giannozzi2017advanced}, forming the calibration pool $\mathcal U_{\mathrm{cal}}$. It is used to test whether conclusions derived from retrospectively labelled data remain visible under newly acquired DFT spectra. We corroborate the same pattern on the held-out labelled pool through representation robustness and acquisition comparisons.

\begin{table*}[t] 
\centering 
\setlength{\tabcolsep}{1.5mm} 
\begin{tabular}{lccccccc} 
\toprule 
Retrieval method & hit@1 & hit@5 & hit@10 & hit@20 & MRR & nDCG@10 & mAP \\ 
\midrule 
Full-spectrum regression $\to$ match & 0.029 & 0.106 & 0.196 & 0.361 & 0.087 & 0.030 & 0.040 \\ 
Peak-vector regression $\to$ match & 0.015 & 0.106 & 0.229 & 0.387 & 0.080 & 0.031 & 0.039 \\ 
TSENN-style equivariant regression & 0.012 & 0.062 & 0.138 & 0.220 & 0.059 & 0.019 & 0.030 \\ 
Mat2Spec-style contrastive spectrum & 0.062 & 0.208 & 0.317 & 0.507 & 0.145 & 0.059 & 0.063 \\ 
\textbf{SPADE} & \textbf{0.103} & \textbf{0.314} & \textbf{0.490} & \textbf{0.660} & \textbf{0.221} & \textbf{0.104} & \textbf{0.093} \\ 
\bottomrule 
\end{tabular} 
\caption{Comparison of adapted end-to-end baselines under a common evaluation protocol.}
\label{tab:retrieval}
\end{table*}

\paragraph{Training and evaluation protocol.}
We remove duplicate C2DB and 2DMatPedia entries by crystal-structure similarity and split materials into $70\%/15\%/15\%$ train, validation, and test subsets. The main retrieval comparison uses a single held-out split, while the controlled Stage~1 attribution study uses five independent splits. For each split seed, we redraw the material split and retrain the five-member Stage~1 ensemble. The validation split is used for Stage~1 checkpoint selection and Stage~2 trajectory generation, while performance is evaluated on the untouched test split. Model and optimization details are provided in Appendix~C. All methods share the same splits, candidate pools, peak processing, match definition, and budgets. At test time, the query source is removed from its candidate pool. Task~B uses a $480$-material held-out pool with $333.8\pm12.6$ answerable queries across splits, and candidate spectra remain hidden until acquisition. A B1 budget unit reveals one query--candidate evaluation, whereas a B2 unit reveals one candidate spectrum reusable across all queries. B1 and B2 results are averaged over five and ten split seeds, respectively.

\paragraph{Baselines.}
We compare against representative prediction, retrieval, and sequential-search baselines. The prediction baselines include ALIGNN-based full-spectrum regression and peak-vector regression, together with a TSENN-style E(3)-equivariant e3nn regressor using a scalar $\ell=0$ spectrum readout \cite{hsu2026accurate}; these baselines test whether direct Raman prediction provides an effective basis for candidate matching and whether equivariance improves over standard graph encoders. A Mat2Spec-style contrastive retriever with probabilistic Gaussian embeddings and self-positive InfoNCE \cite{kong2022density} tests retrieval without explicit spectrum reconstruction. For B1 query allocation, we compare SPADE with round-robin and static-prior allocation and evaluate horizons $h\in\{1,3,5\}$. For pre-hit within-query acquisition, we compare the static retrieval walk with greedy, UCB, pure uncertainty, and random selection. We further compare random and prior-selected reference sets to evaluate reference-guided targeting. For shared-cache acquisition, we compare predicted-count greedy with random selection, farthest-first ($k$-center), pure and count-quality DPP, facility location, $k$-means medoids, uncertainty--diversity, and the previous redundancy-discounted rule; oracle marginal coverage provides a privileged upper reference.

\subsection{Results and Analysis}

\paragraph{SPADE Outperforms Regression and Contrastive Retrieval (Task A).}
\label{sec:ablation}
Table~\ref{tab:retrieval} compares SPADE with adapted baselines in ranking Raman-matched crystals near the top of the candidate list. Hit@$k$ measures whether a correct match appears within the top $k$ candidates, while MRR, nDCG@10, and mAP assess ranking quality. The prediction-then-match baselines all stay in a low band (hit@10 $0.196$, $0.229$, and $0.138$); notably, the E(3)-equivariant TSENN-style regressor does not outperform the simpler regressors, suggesting that adding equivariance alone does not resolve the gap between spectrum prediction and peak retrieval. The Mat2Spec-style contrastive retriever improves hit@10 to $0.317$ and hit@20 to $0.507$. This full-system comparison is consistent with the hypothesis that direct retrieval is better aligned with candidate ranking than spectrum reconstruction followed by matching; however, because these systems also differ in candidate representation, we next use controlled ablations to isolate the contribution of the training objective and descriptor. SPADE performs best on every metric, reaching hit@1 of $0.103$, hit@10 of $0.490$, hit@20 of $0.660$, and MRR of $0.221$, placing a valid Raman match within the top ten for nearly half of the answerable queries.

\begin{figure}[t]
\centering
\includegraphics[width=\columnwidth]{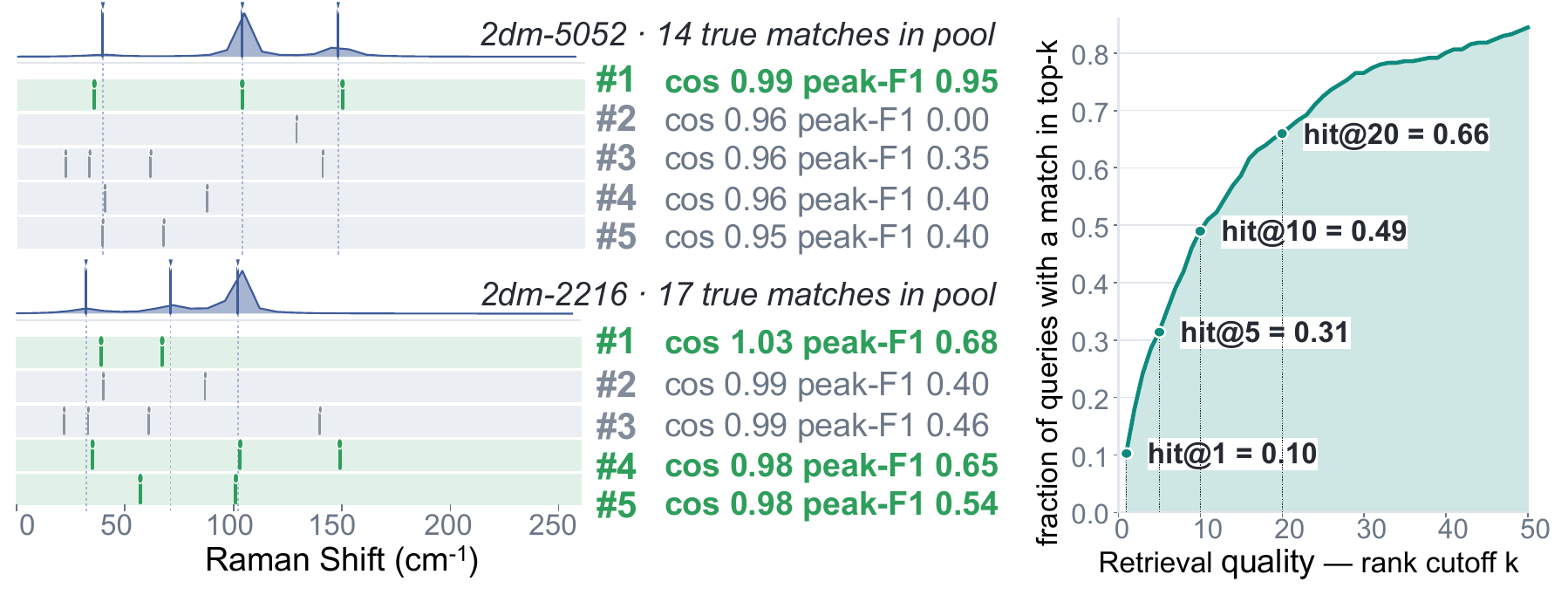}
\caption{SPADE retrieval results. Left: Two representative queries and their top-5 candidates as peak lollipops. Right: cumulative hit@$k$ over held-out queries.}
\label{fig:stage1retr}
\end{figure}

Figure~\ref{fig:stage1retr} shows that the retriever narrows the search space but does not always place the best match first: high embedding similarity may correspond to low peak agreement, and multiple valid matches can appear among the top-ranked candidates. This motivates evaluating retrieval with hit@$k$.

\paragraph{Why Structure--Vibrational Retrieval Helps.}
\label{sec:spike-results}

To test whether local structural similarity transfers Raman-matching reward, we measure the rewards of the most structurally similar candidates of each query's source material, excluding the source itself. Their mean peak-F1 is only $\beta{=}0.13$, close to the random-pair base rate of $0.12$. The pooled local reward autocorrelation is modest, $\rho{=}0.318$, the structural prior--reward correlation is $0.26$, and a structure-only classifier reaches ROC-AUC $0.54$. These results indicate weak local reward transfer in structure space; the same pattern persists across the five candidate representations in Table~\ref{tab:spike_rep}, with rewards among the most similar candidates of $0.135$--$0.147$ versus a $0.116$ base rate and autocorrelations of only $0.32$--$0.37$. Combining the structural and vibrational views improves global match separability from $0.54$ to $0.76$, with the deployed combination performing best.
Table~\ref{tab:stage1} separates the candidate features from the learning framework. With features fixed, contrastive retrieval improves hit@10 by $0.078$--$0.084$ over the strongest simpler baseline for each feature set, and the structure-only contrastive retriever ($0.424$) already exceeds both simpler methods using the vibrational descriptor ($\le 0.372$). Adding the vibrational view raises hit@10 to $0.454$, and replacing standard self-positive InfoNCE with multi-positive supervision improves it by $0.054$ (structure-only) and $0.081$ (dual-view) in all five splits. Fusion variants and higher-capacity encoders (Appendix~E) perform comparably or worse. Together, the vibrational view improves global ranking but does not produce strong local reward transfer.

\begin{table}[t]
\centering
\setlength{\tabcolsep}{1mm}
{\small
\begin{tabular}{lccc}
\toprule
Representation & Retrieval AUC & $\beta$ (local F1) & $\rho$ (autocorr.) \\
\midrule
Structure                 & $0.54$ & $0.135$ & $0.318$ \\
Vibrational descriptor    & ---    & $0.135$ & $0.362$ \\
Composition / mass        & ---    & $0.143$--$0.147$ & $0.357$--$0.359$ \\
Structure $+$ vibrational & $0.76$ & $0.142$ & $0.371$ \\
\midrule
Random / base rate        & ---    & $0.116$--$0.117$ & $0.262$ \\
\bottomrule
\end{tabular}}
\caption{Locality statistics of the Raman-matching reward across five structural representations.}
\label{tab:spike_rep}
\end{table}

\begin{table}[t]
\centering
\setlength{\tabcolsep}{1mm}
{\small
\begin{tabular}{lccc}
\toprule
hit@10 & Struct. & Vib. & Struct.+Vib. \\
\midrule
\multicolumn{4}{@{}l}{\emph{(a) Fixed candidate features, varied retrieval method}}\\
Reference kNN            & 0.263 & 0.367 & 0.359 \\
Ridge $\to$ match        & 0.346 & 0.368 & 0.372 \\
Contrastive (SPADE)      & \textbf{0.424} & \textbf{0.452} & \textbf{0.454} \\
\midrule
\multicolumn{4}{@{}l}{\emph{(b) Fixed contrastive retriever, varied objective}}\\
Self-positive InfoNCE    & 0.370 & ---   & 0.373 \\
Multi-positive (SPADE)   & \textbf{0.424} & --- & \textbf{0.454} \\
\bottomrule
\end{tabular}}
\caption{Controlled Stage-1 attribution (hit@10), averaged over five held-out splits.}
\label{tab:stage1}
\end{table}

\begin{table}[t]
\centering
\setlength{\tabcolsep}{1.1mm}
{\small
\begin{tabular}{lcc}
\toprule
Acquisition strategy
& $\mathcal U_{\mathrm{cal}}$
& held-out $V_R$ \\
& median DFT-to-hit $\downarrow$
& success@10 $\uparrow$ \\
\midrule
Static ensemble prior
& $\mathbf{9.5}$
& $\mathbf{0.488}$ \\
Greedy / exploitation
& $24$
& --- \\
$\mathrm{UCB}_{\kappa=0.5}$
& $27$
& $0.480$ \\
$\mathrm{UCB}_{\kappa=1}$
& $30$
& $0.468$ \\
$\mathrm{UCB}_{\kappa=2}$
& $42$
& $0.415$ \\
Pure uncertainty sampling
& ---
& $0.082$ \\
Random
& ---
& $0.138$ \\
\bottomrule
\end{tabular}}
\caption{Pre-hit acquisition performance on the prospective
$\mathcal U_{\mathrm{cal}}$ and held-out $V_R$ pools.}
\label{tab:acq}
\end{table}

The empirical results support this mechanism without assuming an ideal spike-shaped reward field. On the prospective calibration pool $\mathcal U_{\mathrm{cal}}$, the static retrieval prior reaches the known self-match in a median of $9.5$ calls, whereas greedy and UCB acquisition require $24$--$42$ calls (Table~\ref{tab:acq}). The remaining dependence on $\kappa$ indicates that the real pool departs from the idealized constant-background model, while preserving the qualitative result that stronger geometry-driven exploration is less effective before an informative observation is found.
The same ordering appears on the 480-material held-out pool: the static ensemble prior achieves success@10 of $0.488$, compared with $0.480$--$0.415$ for increasingly exploratory UCB variants. Pure uncertainty sampling reaches $0.082$, below random search at $0.138$. Low reward among the most similar candidates and weak local autocorrelation support retaining the global retrieval prior.

\begin{table}[t]
\centering
\setlength{\tabcolsep}{0.9mm}
\newcommand{\ms}[2]{$#1_{\pm#2}$}
\small
\begin{tabular}{lcccc}
\toprule
\#resolved@$B$ & $B{=}50$ & $B{=}200$ & $B{=}500$ & $B{=}1000$ \\
\midrule
Round-robin                 & \ms{4.2}{2.8} & \ms{18.6}{6.7} & \ms{41.6}{12.6} & \ms{67.6}{10.9} \\
Static prior ($\mu$)         & \ms{2.8}{1.6} & \ms{16.8}{4.5} & \ms{41.8}{12.6} & \ms{72.8}{18.0} \\
\midrule
\textbf{SPADE} ($h{=}1$)    & \ms{\mathbf{13.8}}{3.4} & \ms{\mathbf{38.6}}{7.8} & \ms{\mathbf{65.2}}{8.5} & \ms{\mathbf{95.6}}{14.8} \\
\midrule
Ratio to best baseline & $3.3\times$ & $2.0\times$ & $1.5\times$ & $1.3\times$ \\
\bottomrule
\end{tabular}
\caption{Query-conditioned discovery on the held-out pool: SPADE ($h{=}1$) vs. baselines.}
\label{tab:allocation}
\end{table}

\paragraph{Adaptive Feedback Improves Query-Conditioned Discovery (Task~B1).}
Under a shared evaluation budget, we evaluate the two B1 components separately. In the allocation experiment, evaluations are assigned across unresolved queries while the within-query order remains fixed to the Stage~1 ranking; reference-guided within-query targeting is then evaluated independently under an equal per-query reference budget. On the held-out pool, the learned allocator resolves more queries than round-robin and static-prior allocation across the full budget range (Table~\ref{tab:allocation}). Relative to the stronger baseline in each split, the gain reaches $3.3\times$ at $B{=}50$ and $2.0\times$ at $B{=}200$, and remains positive at larger budgets: $1.5\times$ at $B{=}500$ and $1.3\times$ at $B{=}1000$. Equivalently, SPADE reaches a fixed discovery count using up to $2.1\times$ fewer verification actions, with the largest benefit under tight budgets. The allocator combines initial query difficulty with feedback revealed during search. A single-split ablation suggests that revealed near-miss magnitudes provide modest additional value at larger budgets. The retrieval score of the next candidate and the best observed near-miss are the most important features in the value model, while uncertainty and score-curve features contribute less (Fig.~\ref{fig:stage2}). Additional baselines and horizon studies are reported in Appendix~D.

Within each selected query, we test whether a fixed reference budget is better spent on retrieval-selected or random candidates. With $K=5$ acquired reference spectra and five subsequent reranked candidates, retrieval-selected references achieve a best surfaced soft peak-F1 of $0.518$, compared with $0.426$ for random references at equal DFT cost and equal candidate exposure (Table~\ref{tab:b1ablation}). The prior-only condition reaches $0.456$ while surfacing five candidates without reference DFT calls, and is therefore a lower-cost diagnostic. Structure-space propagation reaches a similar $0.512$, indicating that informative reference selection matters more than propagation space.

\begin{figure}[t]
\centering
\includegraphics[width=\columnwidth]{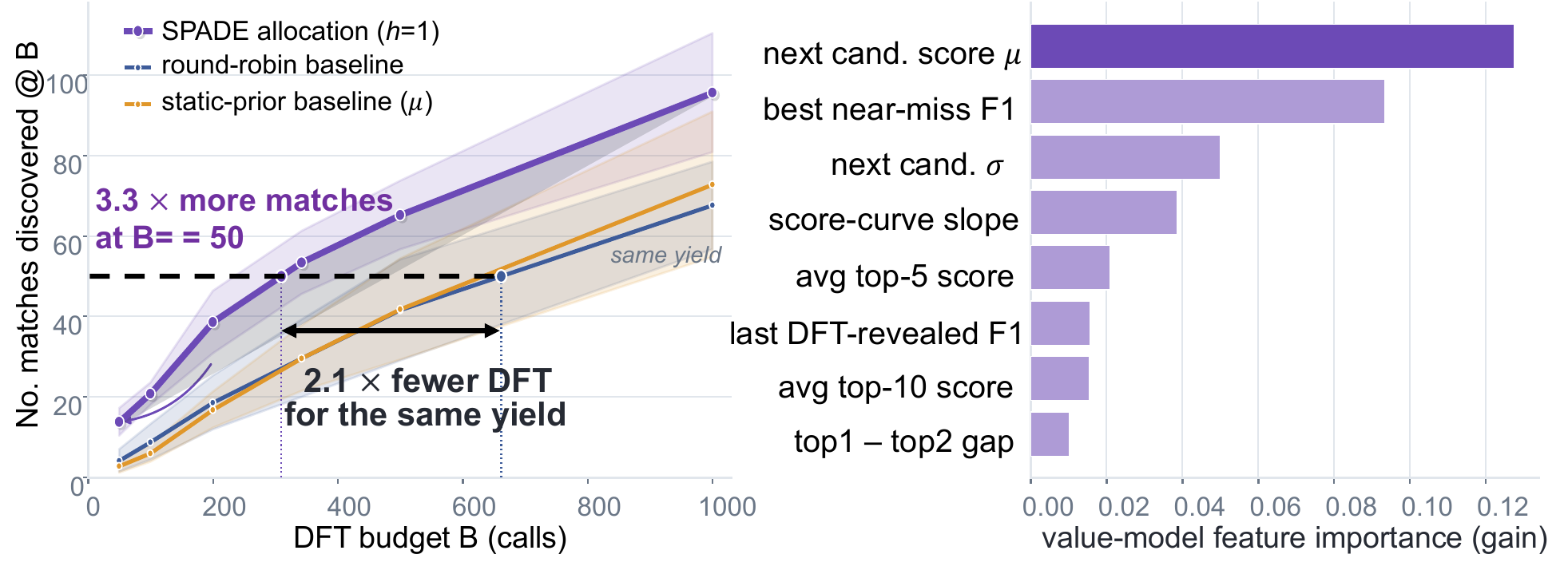}
\caption{Stage~2 budgeted discovery. Left: performance of SPADE and allocation baselines across DFT budgets. Right: feature importance of the query-allocation value model.}
\label{fig:stage2}
\end{figure} 

\begin{table}[t]
\centering
\setlength{\tabcolsep}{1.2mm}
{\small
\begin{tabular}{lc}
\toprule
Reference condition & best surfaced soft peak-F1 \\
\midrule
Prior only (5 surfaced, 0 DFT)
& $0.456{\pm}0.016$ \\
Random references (10 surfaced, 5 DFT)
& $0.426{\pm}0.005$ \\
\textbf{SPADE references} (10 surfaced, 5 DFT)
& $\mathbf{0.518{\pm}0.010}$ \\
\quad structure-space propagation
& $0.512{\pm}0.012$ \\
\bottomrule
\end{tabular}}
\caption{Reference-guided targeting under matched reference budgets.}
\label{tab:b1ablation}
\end{table}

\paragraph{Shared-Cache Discovery Is Driven by Predicted Coverage (Task~B2).}
In shared-cache acquisition, each computed spectrum is reused across all queries, so the central challenge is to identify candidates with high cross-query yield. Under a tight budget ($B=50$), random acquisition resolves $149.2$ queries, whereas coverage-agnostic diversity policies perform worse: farthest-first resolves $49.6$, pure DPP $55.3$,
facility location $117.3$, and uncertainty--diversity $81.1$ queries. These results indicate that geometric novelty is a poor proxy for useful Raman coverage and often selects low-yield outliers.
The strongest deployable policy is predicted-count greedy, which selects the uncomputed candidate with the largest predicted coverage count. It resolves $183.8$ queries, a $23.2\%$ improvement over random acquisition. It outperforms the redundancy-discounted policy ($170.4$) in all ten splits at $B=50$ under a paired Wilcoxon test ($p=0.002$). Count-quality DPP reaches $170.6$, indicating that most of the gain comes from predicted coverage magnitude.
Predicted-count greedy uses total coverage as a proxy for marginal coverage, with consistent gains across pool sizes, query distributions, and held-out families (Appendix~E).

\begin{table}[t]
\centering
\setlength{\tabcolsep}{1.2mm}
{\small
\begin{tabular}{lc}
\toprule
Shared-cache policy & \#resolved@$B{=}50$ \\
\midrule
Random candidate & $149.2$ \\
Farthest-first / $k$-center & $49.6$ \\
Pure DPP & $55.3$ \\
Facility location & $117.3$ \\
$k$-means medoids & 120.4 \\
Uncertainty--diversity & $81.1$ \\
Count-quality DPP & $170.6$ \\
Redundancy-discounted & $170.4$ \\
\textbf{Predicted-count greedy} & $\mathbf{183.8}$ \\
\midrule
Oracle marginal coverage (privileged) & $271.9$ \\
\bottomrule
\end{tabular}}
\caption{Shared-cache acquisition baselines at $B=50$.}
\label{tab:b2baselines}
\end{table}

\begin{figure}[t]
\centering
\includegraphics[width=0.98\columnwidth]{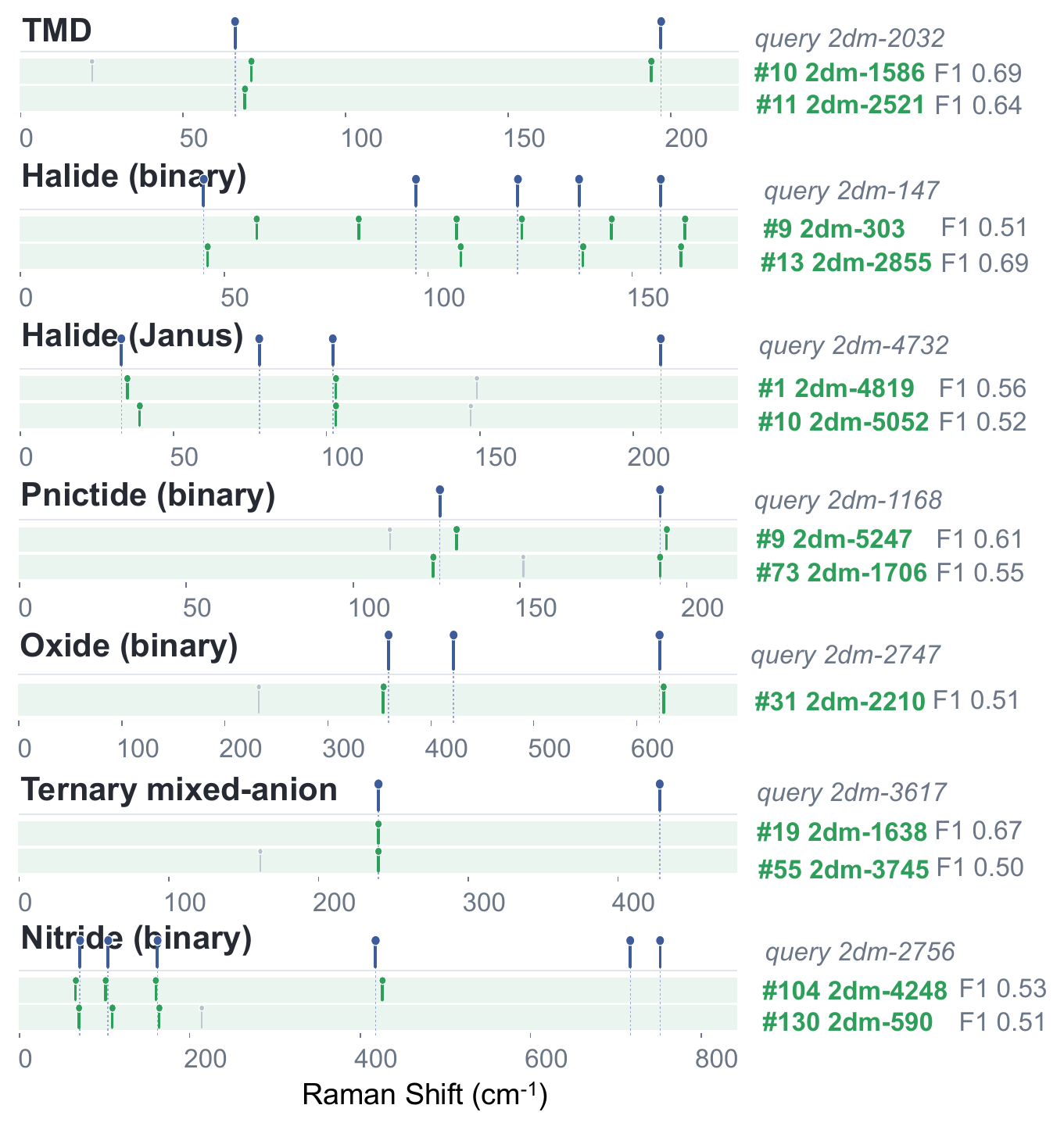}
\caption{Per-family end-to-end discovery for the query closest to each family's median DFT-to-first-match.}
\label{fig:family}
\end{figure}

\paragraph{Cross-Family Discovery Examples.}
Figure~\ref{fig:family} connects the discovery results to the
chemistry-family analysis introduced with the dataset. One
representative query is shown for each family, selected near the family-median DFT cost to first valid match. This cost varies sharply across families: $2$ for Halide--Janus, $31$ for oxides, and $104$ for nitrides, where valid matches are sparse. SPADE also retrieves valid Raman matches across chemical families, highlighting the limitations of family-specific screening.

\section{Conclusion}

We introduced SPADE for Raman-guided retrieval and budgeted discovery of two-dimensional crystals. Motivated by weak local reward transfer, SPADE combines global cross-modal retrieval with adaptive verification, achieving hit@10 of $49\%$ on answerable held-out queries and improving discovery efficiency, particularly under tight budgets.

For reusable spectrum acquisition, predicted-count greedy improves shared-cache discovery by $23.2\%$ over random acquisition at $B=50$, while the gap to oracle marginal coverage highlights the difficulty of predicting query-specific coverage. SPADE provides a route to Raman-guided crystal screening within existing libraries. Its yield-oriented allocation favors promising queries under tight budgets, while recovery of harder queries depends on library coverage and initial retrieval quality. These findings motivate extending Raman-guided screening to broader material systems.

\section*{Acknowledgments}

This work was funded by the Royal Society University Research Fellowship URF\textbackslash R1\textbackslash 221096 and UK Research and Innovation Grant [EP/X017575/1].

\bibliography{siref}

\clearpage

\appendix

\twocolumn[
  \begin{@twocolumnfalse}
    \begin{center}
      {\LARGE \textbf{Supporting Information for SPADE: Budgeted Cross-Modal Retrieval for Raman-Guided Discovery of Two-Dimensional Crystals}} \\ 
    \end{center}
    \vspace{1.5em} 
  \end{@twocolumnfalse}
]

\section{Reward, Metrics, and Peak Processing}
\label{app:tasks}

This appendix gives the details of the reward, the metrics, and the peak pipeline that are not stated in the main text.

\subsection{Soft Peak-F1: Tolerance and Matching}
\label{app:softf1}

We write $r_q(c)=\mathrm{softF1}(P_q,P_c)$ and
$\mathcal P_q^{+}=\{c\in\mathcal C_q: r_q(c)\ge\tau\}$ with $\tau=0.5$, where $\mathcal C_q$ is the evaluation pool with the query's source material removed. A query is \emph{answerable} when $\mathcal P_q^{+}\neq\varnothing$; Task~A ranking metrics and single-query success rates are computed over answerable queries.

The matching is one-to-one and query-conditioned: the admissibility tolerance is set by the
\emph{query} peak, and the Gaussian scale is $\sigma(\nu)=\kappa\,\delta(\nu)$ with $\kappa=0.5$, so $\kappa\!\to\!\infty$ recovers hard $0/1$ matching inside $\delta$. The tolerance is band-dependent, tightest in the $100$--$500$~cm$^{-1}$ fingerprint band:
\[
\delta(\nu)=
\left\{
\begin{array}{l}
10\,\mathrm{cm}^{-1},\quad 100\le \nu\le 500,\\
20\,\mathrm{cm}^{-1},\quad \nu<100 \ \ \text{or}\ \ 500<\nu\le 1000,\\
40\,\mathrm{cm}^{-1},\quad \nu>1000 .
\end{array}
\right.
\]
Detection discards everything below $20$~cm$^{-1}$, so $\delta$ covers the whole detected range. The default band edges and widths are set \emph{a priori} and held fixed unless explicitly varied in the criterion-sensitivity experiments.

Pairs are formed for $|\nu_i-\nu_j|\le\delta(\nu_i)$, sorted by increasing $|\nu_i-\nu_j|$, and accepted greedily only if neither peak is already matched; equal-distance ties are broken by query-peak index and then candidate-peak index. If either peak set is empty we set $\mathrm{softF1}=0$.

Greedy matching is not the globally optimal one-to-one assignment, but on all $480\times480$ held-out pairs it is indistinguishable from the Hungarian optimum: Pearson $r=0.9999$ between the two soft-F1 values, $99.998\%$ label agreement at $\tau{=}0.5$ ($4$ of $\approx\!230$K pairs flip), mean F1 $0.11604$ vs.\ $0.11611$, and hit@10 differing by $0.002$. We therefore use the cheaper greedy matcher throughout.

\subsection{Ranking and Discovery Metrics}
\label{app:metrics}

Let the candidates of $\mathcal C_q$ be sorted by decreasing score, with $\operatorname{rank}_q(c)$ the position of $c$, and let $\mathcal Q$ be the answerable queries. Relevance is binary, given by membership in $\mathcal P_q^{+}$.
\[
\mathrm{hit}@k
=
\frac{1}{|\mathcal Q|}
\sum_{q\in\mathcal Q}
\mathbf 1\bigl[\,\exists\, c\in\mathcal P_q^{+}:\operatorname{rank}_q(c)\le k\,\bigr],
\]
\[
\mathrm{MRR}
=
\frac{1}{|\mathcal Q|}
\sum_{q\in\mathcal Q}
\frac{1}{\min_{c\in\mathcal P_q^{+}}\operatorname{rank}_q(c)} .
\]
With $\mathrm{Prec}_q@r=|\{c\in\mathcal P_q^{+}:\operatorname{rank}_q(c)\le r\}|/r$,
\[
\mathrm{AP}(q)
=
\frac{1}{|\mathcal P_q^{+}|}
\sum_{c\in\mathcal P_q^{+}}
\mathrm{Prec}_q@\operatorname{rank}_q(c),
\mathrm{mAP}=\frac{1}{|\mathcal Q|}\sum_{q}\mathrm{AP}(q),
\]
\[
\mathrm{nDCG}@10(q)
=
\frac{1}{Z_q}
\sum_{c\in\mathcal P_q^{+},\ \operatorname{rank}_q(c)\le 10}
\frac{1}{\log_2\!\bigl(\operatorname{rank}_q(c)+1\bigr)},
\]
\[
Z_q=\sum_{i=1}^{\min(10,\,|\mathcal P_q^{+}|)}\frac{1}{\log_2(i+1)} .
\]

For Task~B we use three names consistently. \emph{DFT-to-first-match} is the number of verifications a single-query walk needs to reach its first candidate with $r_q(c)\ge\tau$. \emph{success@$B$} is the fraction of answerable queries whose DFT-to-first-match is at most $B$, when each query has its own budget $B$. \emph{\#resolved@$B$} is the number of answerable queries resolved when a \emph{shared} budget $B$ has been spent; it is the B1 and B2 objective, and policy comparisons are reported as its ratio at fixed $B$. The two settings differ only in what one unit buys: under B1 one query--candidate verification, under B2 one distinct candidate spectrum that is thereafter visible to every query.

\subsection{Peak Signal Design}
\label{app:peak}

\paragraph{Detection.} From a $1$~cm$^{-1}$-grid spectrum we take prominence-based peaks with threshold $0.5\%$ of the spectrum range and minimum separation $5$~cm$^{-1}$, discard the region below $20$~cm$^{-1}$, and keep up to $K{=}12$ positions ranked by prominence. The spectra are sparse: median $\approx\!4$ peaks per material, and the cap binds for $\approx\!5\%$ of materials.

\paragraph{Multi-resolution warp.} A monotonic piecewise-linear warp $\nu\mapsto u$ with anchors $\nu=[0,100,500,1000,4000]\mapsto u=[0,100,700,1000,1200]$ stretches the $100$--$500$~cm$^{-1}$ fingerprint band and compresses the $1000$--$4000$ region, so a fixed encoder width on the uniform $u$-grid gives high $\nu$-resolution where matches are decided.

\paragraph{Max-Gaussian encoder.} Each warped peak becomes an equal-height Gaussian of width $\sigma_u{=}10$ (warped units) on a uniform $512$-bin $u$-grid; bins are combined by \emph{max}, not sum, so the vector encodes peak presence, and is $L_2$-normalized. The width absorbs the $\sim\!10$~cm$^{-1}$ cross-protocol position drift.

\paragraph{Frequency calibration.} The pipeline provides a linear calibration hook $\nu'=a\nu+b$ for the systematic shift between spectra computed under different protocols \cite{barclay2017accurate,fischer2016infrared}. In every experiment reported here it is the identity ($a{=}1$, $b{=}0$), since each evaluation pool is internally protocol-consistent.

\subsection{Peak Positions versus Full Spectra, and Peak Extraction}
\label{app:peak-vs-full}

\paragraph{Why peak positions.} Raman mode frequencies are set by the zone-centre phonons of the crystal and are reproducible across instruments and computational protocols up to a systematic, calibratable offset. The other attributes of a spectrum are much less comparable between a computed library and a query: relative intensities depend on the Raman tensor and therefore on polarization geometry, crystal orientation, excitation wavelength, layer number, and, in DFT, on the functional and pseudopotential; harmonic DFT linewidths are set by a user-chosen broadening, whereas measured widths reflect temperature, strain, defects, and instrument resolution. Intensity is therefore used only to decide which positions are real peaks.

\paragraph{Controlled comparison with full-spectrum matching.} This test does not use the peak-F1 labels. For $400$ library materials, each $1$~cm$^{-1}$ spectrum is perturbed and the perturbed spectrum is ranked against all $3{,}200$ clean library spectra, either by full-profile Pearson correlation over $20$--$1500$~cm$^{-1}$ or by soft peak-F1 between peaks re-detected on the perturbed spectrum and the library peaks; ties are assigned their average rank. Table~\ref{tab:peak-vs-full} reports how often the material's own spectrum is ranked first (top-1) or within the top ten (top-10). Mode-wise intensity changes multiply the spectrum by a log-normal field correlated over $\approx\!10$~cm$^{-1}$ with standard deviation $0.6$ (moderate) or $1.0$ (strong); broadening applies an additional Gaussian of width $6$~cm$^{-1}$; the frequency offset rescales the frequency axis by $0.98$ or $1.02$. Full-profile similarity is especially sensitive to small frequency offsets, because narrow bands stop overlapping after a $2\%$ shift, whereas a tolerance-based peak match absorbs it. The peak-based route relies on a noise-adaptive peak detector, with the prominence threshold set relative to the estimated noise level of the spectrum; in this test the query peaks are re-detected in this way.

\begin{table}[t]
\centering
\setlength{\tabcolsep}{1mm}
{\small
\begin{tabular}{lcc}
\toprule
Perturbation & Full-profile Pearson & Peak positions \\
\midrule
None (clean)                      & 1.00 / 1.00 & 0.98 / 1.00 \\
Mode-wise intensity, moderate     & 0.78 / 0.95 & 0.87 / 0.97 \\
Mode-wise intensity, strong       & 0.48 / 0.78 & 0.67 / 0.85 \\
Extra broadening, $6$~cm$^{-1}$   & 0.80 / 1.00 & 0.88 / 0.96 \\
Frequency scale $0.98$            & 0.18 / 0.36 & 0.48 / 0.90 \\
Frequency scale $1.02$            & 0.18 / 0.38 & 0.52 / 0.94 \\
\bottomrule
\end{tabular}}
\caption{Self-identification among $3{,}200$ library spectra after perturbation ($400$ queries),
as top-1 / top-10 accuracy.}
\label{tab:peak-vs-full}
\end{table}

\paragraph{Peak-extraction parameters.} Table~\ref{tab:peak-extraction} varies the query-side peak detector while keeping the clean DFT match labels fixed (five held-out split seeds, standard retriever). Hit@10 changes by at most $0.026$ over a twenty-fold range of the prominence threshold and is essentially unchanged by the minimum peak separation; the peak budget $K$ is varied in Appendix~\ref{app:neg-rep}. Adding relative peak heights to the query encoding, with each Gaussian weighted by the square root of the relative height and the model retrained, gives no consistent gain: hit@10 is $0.432$ versus $0.454$ for positions only on clean spectra, and $0.374$ versus $0.364$ on spectra degraded by noise, intensity variation, and a fluorescence-like background.

\begin{table}[t]
\centering
\setlength{\tabcolsep}{1.2mm}
{\small
\begin{tabular}{lc}
\toprule
Peak-detection setting & hit@10 \\
\midrule
Prominence $0.1\%$ / $0.25\%$          & 0.448 / 0.446 \\
Prominence $0.5\%$ (default)           & 0.454 \\
Prominence $1\%$ / $2\%$               & 0.444 / 0.428 \\
Min.\ separation $3$ / $5$ / $10$~cm$^{-1}$ & 0.454 / 0.454 / 0.453 \\
\bottomrule
\end{tabular}}
\caption{Retrieval sensitivity to the query-side peak detector (five split seeds). The default
minimum separation is $5$~cm$^{-1}$.}
\label{tab:peak-extraction}
\end{table}

\subsection{Robustness to Spectral Perturbations}
\label{app:perturb}

Appendix~\ref{app:peak-vs-full} compares spectral representations; here we test how the deployed SPADE retriever behaves when its query spectra are perturbed. Only the query is perturbed, and the positives remain those of the clean DFT spectra, so every condition measures how well SPADE recovers the same valid matches from a degraded query. Results are averaged over five held-out split seeds and three perturbation draws per split. Peak-level perturbations act on the extracted peak list: Gaussian position shifts with standard deviation $\sigma$, a global frequency scaling, random removal of $25\%$ of the peaks, and one added spurious peak. Spectrum-level degradation acts on the full spectrum before peak extraction: a smooth log-normal intensity field (correlation length $\approx\!100$~cm$^{-1}$), a fluorescence-like background, and white noise of $3\%$ of the spectrum maximum, after which peaks are re-detected with the noise-adaptive detector of Appendix~\ref{app:peak-vs-full}. The combined condition applies spectrum-level degradation together with $\sigma{=}5$~cm$^{-1}$ shifts, a frequency scaling drawn from $U(0.98,1.02)$, $25\%$ peak removal, and one spurious peak with probability $0.5$.

Table~\ref{tab:perturb} reports hit@10 and the fraction of clean hit@10 retained. SPADE degrades gracefully: it retains $95\%$ of its clean hit@10 under $5$~cm$^{-1}$ shifts, $86\%$ under $10$~cm$^{-1}$ shifts, $95$--$96\%$ under $\pm3\%$ frequency scaling, $93\%$ with a quarter of the peaks missing, $91\%$ with one spurious peak, and $83\%$ under spectrum-level degradation, and it stays above the structure-only retriever under every condition. As a reference for the information lost by the perturbation itself, the last column matches the perturbed query directly against the true peaks of every candidate; this is not deployable, because it requires all candidate spectra. At $\sigma{=}15$~cm$^{-1}$, SPADE retains $82\%$ of its clean hit@10, compared with $51.5\%$ for direct matching.

Under the combined condition, the learned allocator of Stage~2 remains effective without retraining: at $B{=}50/200/1000$ it resolves $8.2/20.0/61.8$ queries, against $3.0/10.4/42.0$ for round-robin and $0.6/9.6/44.0$ for the static global prior, that is, $2.7\times$, $1.9\times$, and $1.5\times$ the round-robin count.

\begin{table}[t]
\centering
\setlength{\tabcolsep}{0.8mm}
{\small
\begin{tabular}{lccc}
\toprule
Query perturbation & SPADE & Struct.\ only & Direct match \\
\midrule
None (clean)                          & 0.454 (100\%) & 0.424 & 1.000 \\
Shift $\sigma{=}5$~cm$^{-1}$          & 0.431 (95\%)  & 0.398 & 0.907 \\
Shift $\sigma{=}10$~cm$^{-1}$         & 0.389 (86\%)  & 0.376 & 0.674 \\
Shift $\sigma{=}15$~cm$^{-1}$         & 0.372 (82\%)  & 0.361 & 0.515 \\
Scaling $0.97$ / $1.03$               & 0.436 / 0.429 & 0.418 / 0.403 & 0.788 / 0.798 \\
$25\%$ peaks missing                  & 0.423 (93\%)  & 0.377 & 0.927 \\
One spurious peak                     & 0.413 (91\%)  & 0.386 & 0.993 \\
Spectrum-level degradation            & 0.377 (83\%)  & 0.359 & 0.849 \\
Combined                              & 0.325 (72\%)  & 0.312 & 0.599 \\
\bottomrule
\end{tabular}}
\caption{Retrieval hit@10 under query perturbations (five split seeds, three draws each); the
percentage is the fraction of clean SPADE hit@10 retained. Direct match uses the true peaks of
every candidate and is an information-loss reference, not a deployable method.}
\label{tab:perturb}
\end{table}

\section{Reward Geometry and a Stylized Spike Analysis}
\label{app:spike}

This appendix states the neighbourhood convention behind the locality diagnostics of the main text and analyzes the stylized single-target model referenced there. The model is an explanatory limiting case, not a generative assumption for the benchmark.

\paragraph{Physical motivation.}
First-order Raman frequencies are determined by collective phonon modes of the dynamical matrix, so similarity in a structural representation need not imply similarity of the extracted Raman peak sets \cite{baroni2001phonons}. This mechanism motivates, but does not prove, the empirical locality analysis below.

\subsection{Empirical Locality Diagnostics}
\label{app:spike-diag}

The main text defines the locality statistics $\beta_q$ and $\rho$. For all reported results, $\mathcal S_k^q(c)$ contains the $k{=}5$ candidates with the highest cosine similarity to $c$ under the representation being evaluated, excluding both $c$ and the query source $q$. The same convention is used for every representation in the locality comparison. The pooled correlation $\rho$ is computed over all query--candidate pairs with $c\neq q$.

\subsection{Stylized Isolated-Spike Model}
\label{app:spike-model}

Let $\mathcal X=\{x_1,\ldots,x_N\}$ be the candidate pool in a metric space $(\mathcal X,d)$ with stationary kernel
\[
k(x,x')
=
\sigma_f^2
\exp\!\left(
-\frac{d(x,x')^2}{2\ell^2}
\right),
\qquad
k(x,x)=\sigma_f^2 ,
\]
whose induced matrix on the finite pool we assume positive semidefinite; the nugget below then makes every conditioned matrix strictly positive definite. Each acquisition reveals the reward $f$ at one candidate, and $S_t=\{x_1,\ldots,x_t\}$ is the acquired set after $t$ evaluations.

\paragraph{Isolated spike.} A designated target $x^\star$ has $f(x^\star)=f_\star\ge\tau$, and every other candidate sits at a background level
\[
f(x)=\beta+\eta(x),
\qquad
|\eta(x)|\le\eta_{\max},
\qquad x\neq x^\star .
\]
We assume $\beta+\eta_{\max}<\tau$, so $x^\star$ is the unique positive and every pre-hit observation is a miss; Corollary~\ref{cor:multi_positive} drops this. In the centered reward $h=f-\beta$ we have $h(x)=\eta(x)$ off the target and $h(x^\star)=\Delta_\star:=f_\star-\beta>0$; the \emph{ideal} spike is $\eta_{\max}=0$. Only $\Delta_\star>0$ is used, so the target need not be a perfect match. The hitting time is $T=\min\{t\ge1: x_t=x^\star\}$.

\paragraph{Prior.} Static search visits $\mathcal X$ in decreasing order of the prior $\pi$; $R:=T_{\mathrm{static}}$ is the prior rank of $x^\star$, with median $R=9.5$ in our pool. We do not claim that the spike structure implies small $R$; it is a measured property of $\pi$.

\paragraph{GP-BO and tie-breaking.} We use a zero-mean GP with kernel $k$ and nugget $\lambda>0$, so $K_{S_t}+\lambda I$ is strictly positive definite. The nugget is numerical regularization, not a noise model: the reward is deterministic and revealed exactly. For expected improvement \cite{jones1998efficient} we use the zero-offset form $\xi=0$; UCB is $\mathrm{UCB}_\kappa$ \cite{srinivas2009gaussian}. At $t=0$ all variances are equal and $x_1$ is tie-broken by $\pi$, which gives BO its best case. Later ties are broken by a fixed rule independent of rewards and of $\pi$ (smallest candidate index); without it the geometry order $G$ below is not uniquely defined.

\subsection{Pre-Hit Acquisition Collapse}
\label{app:spike-prehit}

\begin{proposition}[Pre-hit acquisition collapse]
\label{prop:pre_spike_collapse}
In the ideal spike model ($\eta_{\max}=0$), condition on $T>t$. Then $h_{S_t}=\mathbf 0$, the posterior satisfies $\mu_{S_t}(x)=0$ for all $x$ and
\[
\sigma^2_{S_t}(x)
=
\sigma_f^2
-
k(x,S_t)
\left(K_{S_t}+\lambda I\right)^{-1}
k(S_t,x),
\]
and for EI with $\xi=0$ and for $\mathrm{UCB}_\kappa$ with any $\kappa>0$,
\[
x_{t+1}
\in
\arg\max_{x\notin S_t}
\sigma_{S_t}(x).
\]
Conditional on $S_t$, this rule depends only on the kernel geometry $\{d(x,x')\}$, not on further values of $\pi$, on $\kappa$, or on the unobserved rewards.
\end{proposition}

Conditional on $T>t$ every observed point is a miss, so $h_{S_t}=\mathbf 0$ and
$\mu_{S_t}(x)=k(x,S_t)(K_{S_t}+\lambda I)^{-1}\mathbf 0=0$. For UCB,
$a_{\mathrm{UCB}}=\mu_{S_t}+\kappa\sigma_{S_t}=\kappa\sigma_{S_t}$, whose maximizer is that of
$\sigma_{S_t}$. For EI the incumbent is $h_{\mathrm{best}}=\max_{x\in S_t}h(x)=0$, so
$z=(\mu_{S_t}(x)-h_{\mathrm{best}})/\sigma_{S_t}(x)=0$ and
\[
\mathrm{EI}(x;S_t)
=
\sigma_{S_t}(x)\bigl[z\Phi_{\mathcal N}(z)+\varphi_{\mathcal N}(z)\bigr]
=
\sigma_{S_t}(x)\,\varphi_{\mathcal N}(0),
\]
with $\Phi_{\mathcal N},\varphi_{\mathcal N}$ the standard normal CDF and density, which is strictly increasing in $\sigma_{S_t}(x)$. The ratio defining $z$ is taken at candidates with $\sigma_{S_t}(x)>0$; a candidate whose posterior variance vanishes carries no improvement and is assigned $\mathrm{EI}=0$ by continuous extension.

\begin{corollary}[Hitting time equals geometry rank]
\label{cor:geometry_rank}
Let $G=(x_1,g_2,g_3,\ldots)$ be the full acquisition order whose first element is the $\pi$-initialized point and whose later elements follow the max-variance rule under the fixed tie-breaking convention. Proposition~\ref{prop:pre_spike_collapse} applies inductively until the hit, so with $\operatorname{rank}_G$ the position in this full order,
\[
T_{\mathrm{BO}}=\operatorname{rank}_G(x^\star),
\qquad
T_{\mathrm{static}}=R .
\]
\end{corollary}

\begin{corollary}[Multiple positives]
\label{cor:multi_positive}
Let $\mathcal X^{+}=\{x:f(x)\ge\tau\}$ and $T=\min\{t:x_t\in\mathcal X^{+}\}$. In the ideal multi-spike model $h(x)=0$ for every $x\notin\mathcal X^{+}$, so conditioning on $T>t$ again gives $h_{S_t}=\mathbf 0$ and Proposition~\ref{prop:pre_spike_collapse} holds verbatim, with
\[
T_{\mathrm{BO}}=\min_{x\in\mathcal X^{+}}\operatorname{rank}_G(x).
\]
\end{corollary}

\paragraph{Departures from the ideal case.} When $\eta_{\max}>0$ the miss observations are no longer exactly zero in centered reward, and the posterior mean is bounded uniformly by $C_t\eta_{\max}$, where $C_t$ is the supremum over unobserved candidates of the $\ell_1$ norm of $k(x,S_t)(K_{S_t}+\lambda I)^{-1}$. The variance-driven order therefore persists whenever those residual mean differences are small relative to the relevant UCB variance gaps, and all else equal a larger $\kappa$ reduces their relative influence. Greedy acquisition ($\kappa=0$) is not rescued by exploitation: in the ideal case $\mu_{S_t}\equiv0$ before the hit, so it is entirely tie-breaking dominated, and in the non-ideal case smooth interpolation from low-valued neighbours can assign $x^\star$ a background-level posterior mean unless a positive residual $\eta$ pulls it upward. We therefore report greedy's measured hitting time rather than claiming a bound.

\subsection{Empirical Calibration and Scope}
\label{app:spike-cal}

The stylized analysis assumes an RBF kernel, whereas the calibration experiment uses
\[
k(x,x')=\max\!\bigl(\cos(z_x,z_{x'}),0\bigr)^2
\]
with $10^{-4}$ numerical jitter. The resulting calibration-pool kernel matrix is positive definite, with minimum eigenvalue $0.052$. Accordingly, Proposition~\ref{prop:pre_spike_collapse} is used only to explain the qualitative pre-hit behaviour and is not claimed as an exact model of the empirical reward field.

\section{Experimental and Implementation Details}
\label{app:setup}

\subsection{Stage-1 Retriever}
\label{app:setup-stage1}
Each epoch consists of one full-batch update, so the softmax denominator contains all training candidates. During training, the query source is retained as a self-positive; at evaluation, it is removed from every candidate pool. Exact architecture and optimization settings are listed in Table~\ref{tab:hparams}.

\begin{table}[t]
\centering
\setlength{\tabcolsep}{1mm}
\begin{tabular}{ll}
\toprule
Component / setting & Value \\
\midrule
\multicolumn{2}{@{}l}{\emph{Stage-1 cross-modal retriever}}\\
Peak prominence budget $K$ & 12 \\
Query peak vector & 512-d (warped max-Gaussian) \\
Candidate views & 256-d structure, 173-d vibrational \\
Score fusion & sum of the two view cosines \\
Projection heads  & 4 (2 candidate, 2 query) \\
\quad hidden width & 256 \\
\quad output dimension & 128 per view ($L_2$-normalized) \\
InfoNCE temperature & 0.1 \\
Optimizer & Adam \\
\quad learning rate & $10^{-3}$ \\
\quad weight decay & $10^{-4}$ \\
Batch & full training split (no mini-batching) \\
Training epochs & 200 \\
Ensemble members & 5 (init.\ seeds $0$--$4$), scores averaged \\
Checkpoint selection & $\arg\max$ val hit@10 \\
\midrule
\multicolumn{2}{@{}l}{\emph{Stage-2 DFT allocation}}\\
Value model & HistGBM classifier \\
\quad max depth & 4 \\
\quad learning rate & 0.08 \\
\quad boosting iterations & 300 \\
\quad min samples per leaf & 40 \\
\quad $L_2$ regularization & 1.0 \\
\quad random state & \texttt{None} (unset) \\
Rollout depth cap $D_{\max}$ & 60 \\
Allocation horizon $h$ & 1 (myopic) \\
\midrule
\multicolumn{2}{@{}l}{\emph{B2 coverage-count predictor}}\\
Model & ridge regression \\
\quad features & cross-modal embedding $+$ intercept \\
\quad regularization $\lambda$ & 1.0 \\
\quad target & revealed coverage count $m(c)$ \\
\quad training data & test-time revealed spectra only \\
\quad refit schedule & after every acquisition, from scratch \\
\quad cold-start & $\hat m\equiv 0$ until 8 spectra revealed \\
\bottomrule
\end{tabular}
\caption{Hyperparameter settings for SPADE.}
\label{tab:hparams}
\end{table}

\subsection{Stage-2 Query-Allocation Model}
\label{app:setup-stage2}
\paragraph{State features.} The state (written $x_q^t$ in the main text; we use $\phi_q$ here to keep $x$ for candidates) is $12$-dimensional. Six \emph{static} score-curve features are computed once from the ranking: the top-$1$ score, the means of the top-$3$, top-$5$ and top-$10$ scores, the top-$1$ minus top-$2$ gap, and the least-squares slope of the top-$10$ curve. Six \emph{dynamic} features describe the current position, where $d$ is the number of previous \emph{failed} verifications on the still-unresolved query: the depth $d$; the ensemble $\mu$, the ensemble $\sigma$, and the number of members ranking it in their own top ten, all evaluated at the \emph{next} unverified candidate; and the two revealed-reward features, the best soft peak-F1 revealed so far and the F1 of the most recent verification. Scores are used unnormalized. Here $\sigma$ is ensemble disagreement, not a GP posterior standard deviation, and is unrelated to $\sigma_{S_t}$ of App.~\ref{app:spike}. In a single split, removing the two revealed-reward features changed \#resolved@$B$ from $46/74/110$ to $42/73/104$ at $B=200/500/1000$, respectively.

\paragraph{Labels and training data.} The value model is a binary classifier. For each query we walk its own $\mu$-ranking and emit one state at every depth $d$ up to and including the depth of its first match, or up to $D_{\max}=60$ for queries with no match in the pool, so states exist only while the query is unsolved and $d$ counts exactly the failures observed so far. The myopic label is $\mathbf 1[\text{the candidate at depth } d \text{ matches}]$; the horizon-$h$ label is $\mathbf 1[\text{a match occurs within the next } h \text{ candidates}]$, used for the $h\in\{3,5\}$ variants. No resampling or class reweighting is applied.

\paragraph{Leakage control and model selection.}
For each split seed, $V_R$ is partitioned $70/15/15$ into training, validation, and test sets. The Stage-1 heads that produce the features are fit on the training split alone. Value-model states are generated from the \emph{validation} split, so the value model never sees states whose retrieval scores come from queries the retriever was fit on, and evaluation uses only test queries.  Because many states from one query enter training, the effective number of independent training units is the number of validation queries. The Stage-2 hyperparameters of Table~\ref{tab:hparams} were fixed \emph{a priori}, and the horizon variants \(h\in\{1,3,5\}\) are trained identically.

\subsection{DFT Reference Calculations}
\label{app:setup-dft}

Raman peaks for the $100$-material $V_U$ calibration pool are computed with Quantum ESPRESSO (\texttt{pw.x}, \texttt{ph.x}, \texttt{dynmat.x}) using LDA norm-conserving ONCVPSP pseudopotentials. Ground states use a $60$~Ry wavefunction cutoff, a $240$~Ry charge-density cutoff, fixed occupations, and an SCF threshold of $10^{-9}$; Monkhorst--Pack grids come from a target spacing of $0.20$~$2\pi/$\AA, with a single $k$-point along any axis carrying a vacuum gap of at least $8$~\AA. Zone-centre ($\mathbf q{=}0$) phonons and Raman activities are obtained by density-functional perturbation theory with $\mathrm{tr2\_ph}=10^{-14}$, including the electric-field response and the acoustic sum rule. The three acoustic modes are discarded and the remaining Raman-active $\Gamma$ frequencies form $P_c$. Each structure runs on one $16$-core HPC node.

\subsection{Computing Infrastructure}
\label{app:setup-compute}

All training, budgeted-discovery simulation, and analysis run on our own workstation, Python~$3.13$ with PyTorch~$2.13.0$, scikit-learn~$1.9.0$, NumPy~$2.4.6$, and SciPy~$1.17.1$; the B2 shared-cache simulations run in a second interpreter on the same machine, Python~$3.11.15$ with NumPy~$2.4.4$ and the same scikit-learn and SciPy versions. First-principles calculations are run on an HPC cluster, so reported budgets count verification actions against a fixed set of precomputed spectra.

\subsection{Algorithms}
\label{app:algos}

\begin{algorithm}[h]
\caption{Stage-1 cross-modal retriever training}
\label{alg:stage1}
\begin{algorithmic}[1]
\STATE \textbf{Input:} training set
$V_{\mathrm{train}}\subset V_R$ (structures $G_c$, DFT spectra); temperature $\tau_{\mathrm{NCE}}{=}0.1$; threshold $\tau{=}0.5$
\FOR{each $c\in V_{\mathrm{train}}$}
  \STATE $P_c\leftarrow$ prominence peaks of the spectrum; $v_c\leftarrow$ warp $+$ max-Gaussian encoding of $P_c$ (App.~\ref{app:peak})
  \STATE $g_c\leftarrow$ frozen structure embedding; $d_c\leftarrow$ hand-crafted vibrational descriptor
\ENDFOR
\STATE positives $\mathcal P_{qc}\leftarrow \mathbf 1\!\left[\mathrm{softF1}(P_q,P_c)\ge\tau\right]$ (multi-positive graph)
\FOR{epoch $=1,\dots,200$}
  \STATE candidate views $z_c^{(s)}{=}f_c^{(s)}(g_c)$, $z_c^{(p)}{=}f_c^{(p)}(d_c)$; query projections $z_q^{(s)}{=}f_q^{(s)}(v_q)$, $z_q^{(p)}{=}f_q^{(p)}(v_q)$ (all $L_2$-normalized)
  \STATE logits $L_{qc}{=}\big(z_q^{(s)}\!\cdot\!z_c^{(s)}+z_q^{(p)}\!\cdot\!z_c^{(p)}\big)/\tau_{\mathrm{NCE}}$; targets $\bar{\mathcal P}^{\mathrm{row}}$ (row-normalized threshold positives; the self-positive diagonal is retained)
  \STATE $\mathcal L{=}-\tfrac{1}{|Q|}\sum_q\sum_c \bar{\mathcal P}^{\mathrm{row}}_{qc}\,\log\mathrm{softmax}_c(L_{qc})$ (multi-positive soft-target InfoNCE, query-to-candidate)
  \STATE update the four heads jointly by Adam; every 10 epochs evaluate val hit@10
\ENDFOR
\STATE \textbf{return} the four heads at $\arg\max$ val hit@10; score $s(q,c)=\cos(z_q^{(s)},z_c^{(s)})+\cos(z_q^{(p)},z_c^{(p)})$
\end{algorithmic}
\end{algorithm}

\begin{algorithm}[h]
\caption{B1 query allocation with a fixed within-query retrieval order (myopic $h{=}1$)}
\label{alg:stage2}
\begin{algorithmic}[1]
\STATE \textbf{Input:} queries $Q$, per-query candidate lists ranked by $s(q,\cdot)$; budget $B$; value model $V_\psi$ (HistGBM)
\STATE failure count $d_q\leftarrow 0$, best F1 $b_q\leftarrow 0$, last F1 $\ell_q\leftarrow 0$ for all $q$; spent $\leftarrow 0$
\WHILE{spent $< B$ \textbf{and} some query has an unverified candidate}
  \FOR{each unresolved query $q$}
    \STATE $\phi_q\leftarrow$ (score-curve features, $d_q$, next candidate's $\mu/\sigma$/votes, $b_q$, $\ell_q$)
    \STATE $\hat v_q\leftarrow V_\psi(\phi_q)$ \quad(predicted $P$(next DFT call resolves $q$))
  \ENDFOR
  \STATE $q^\star\leftarrow\arg\max_q \hat v_q$
  \STATE $c^\star\leftarrow$ next unverified candidate of $q^\star$; spend one DFT call to reveal $P_{c^\star}$; spent $\leftarrow$ spent $+1$
  \STATE $r^\star\leftarrow \mathrm{softF1}(P_{q^\star},P_{c^\star})$
  \IF{$r^\star\ge\tau$}
    \STATE mark $q^\star$ resolved
  \ELSE
    \STATE $d_{q^\star}\leftarrow d_{q^\star}+1$;\quad $\ell_{q^\star}\leftarrow r^\star$;\quad $b_{q^\star}\leftarrow\max(b_{q^\star},r^\star)$
  \ENDIF
\ENDWHILE
\STATE \textbf{return} resolved queries and their verified matches
\end{algorithmic}
\end{algorithm}

\section{Additional Task-B Results}
\label{app:taskb}




\subsection{B1: Component Attribution}
\label{app:taskb-components}

Table~\ref{tab:b1components} attributes the B1 gain under matched verification budgets, using the same five split seeds, held-out pools, and \#resolved@$B$ metric as the main-text allocation table. Panel~(a) adds components cumulatively, starting from a structure-only retriever trained with standard self-positive InfoNCE and round-robin allocation. Under round-robin allocation, multi-positive supervision and the vibrational view raise the number of resolved queries at $B{=}200$ from $9.6$ to $11.2$ and then to $18.6$. Replacing round-robin with learned allocation further raises it to $38.6$. Panel~(b) holds the deployed dual-view multi-positive retriever and the within-query candidate order fixed and varies only the allocator; all of its rows come from a single run, so the allocators are compared on identical splits and rollouts. A failure-penalized priority ($\mu-0.02\times$failures) performs close to round-robin, whereas both learned value models are well ahead; a logistic-regression value model already outperforms every non-learned policy, and the gradient-boosted value model deployed in SPADE is best at every budget. Because the value model is trained without a fixed random state, its results vary slightly between runs: the SPADE row of panel~(b) ($12.2/36.8/66.0/96.2$) differs slightly from the main-text values reproduced in panel~(a) ($13.8/38.6/65.2/95.6$), whereas the non-learned baselines are deterministic and identical to the main-text values.

\begin{table}[t]
\centering
\setlength{\tabcolsep}{1mm}
{\small
\begin{tabular}{lcccc}
\toprule
\#resolved@$B$ & $50$ & $200$ & $500$ & $1000$ \\
\midrule
\multicolumn{5}{@{}l}{\emph{(a) Cumulative pipeline}}\\
Struct., self-pos.\ + RR      & 1.0 & 9.6  & 26.2 & 48.0 \\
\quad + multi-positive         & 1.8 & 11.2 & 28.8 & 52.2 \\
\quad + vibrational view       & 4.2 & 18.6 & 41.6 & 67.6 \\
\quad + learned allocation     & \textbf{13.8} & \textbf{38.6} & \textbf{65.2} & \textbf{95.6} \\
\midrule
\multicolumn{5}{@{}l}{\emph{(b) Allocator, dual-view retriever fixed}}\\
Round-robin                    & 4.2  & 18.6 & 41.6 & 67.6 \\
Static prior ($\mu$)           & 2.8  & 16.8 & 41.8 & 72.8 \\
Failure-penalized $\mu$        & 3.8  & 20.2 & 46.4 & 75.0 \\
Logistic-regression value      & 11.4 & 30.2 & 59.2 & 89.6 \\
\textbf{SPADE} (HistGBM value) & \textbf{12.2} & \textbf{36.8} & \textbf{66.0} & \textbf{96.2} \\
\bottomrule
\end{tabular}}
\caption{B1 component attribution under matched budgets (five split seeds). RR: round-robin.
The last row of (a) reproduces the main-text allocation table; all rows of (b) come from a
single run.}
\label{tab:b1components}
\end{table}

\subsection{B1: Allocation Horizon and Reference-Guided Targeting}
\label{app:taskb-b1}

At $B{=}50/200/500/1000$ the deployed myopic policy ($h{=}1$) resolves $13.8/38.6/65.2/95.6$ queries, versus $11.2/33.8/57.8/88.0$ for $h{=}3$ and $9.2/28.0/49.8/81.6$ for $h{=}5$. The myopic policy is best at every budget, consistent with longer horizons compounding value-estimation error without compensating information when pre-hit feedback is weak.

For each answerable query, the reference-based conditions acquire $K{=}5$ references and then surface five reranked candidates. The reported score is the best reward among the references and the reranked shortlist. Random and SPADE references are matched in both DFT spend and candidate exposure, making $0.518$ versus $0.426$ the primary comparison. The prior-only condition surfaces five candidates without reference DFT and is therefore not budget-matched. Structure-space propagation reaches $0.512$, close to the cross-modal result $0.518$; this control does not separately identify the effects of reference selection and revealed reward weighting.

\subsection{B2: Shared-Cache Baselines and Coverage Structure}
\label{app:taskb-b2}
All B2 policies use the same $480$-material pool, ten split seeds, soft peak-F1 threshold $\tau=0.5$, and \#resolved@$B$ metric. Random selection is averaged over $50$ permutations per split. Policies whose trajectory depends on the first pick are averaged over independent random initializations per split: $15$ for the three count-based policies and $5$ for the diversity policies.

\paragraph{Coverage predictor.}
The coverage-count predictor $\hat m$ is a ridge regression on the fixed $256$-dimensional cross-modal candidate representation, namely the concatenation of the $128$-dimensional structure and $128$-dimensional vibrational shared-space projections, $L_2$-normalized and augmented with an intercept ($257$ features), with regularization $\lambda=1.0$. Its target is the revealed coverage count $m(c)=\#\{q:\mathrm{softF1}(P_q,P_c)\ge\tau\}$ of a candidate whose spectrum has been computed, which is observable at test time because all query spectra are known. There is no offline training set and no warm start: the predictor is fit only on test-time revealed observations, is refit from scratch on all of them after every acquisition, and is never combined with $V_R$ training data.

\paragraph{Baselines.}
We compare predicted-count greedy with random selection, farthest-first ($k$-center), pure and count-quality DPP, facility location, $k$-means medoids, and an uncertainty--diversity policy. The diversity baselines operate in the same candidate embedding space, with similarity $\kappa(z_c,z_{c'})$ given by the cosine of the $L_2$-normalized representations; count-quality DPP additionally uses predicted coverage $\hat m(c)$. Farthest-first starts from a uniformly random candidate and then repeatedly takes $\arg\min_c\max_{s\in S_t}\kappa(z_c,z_s)$. Both DPP variants maximize the log-determinant of the linear kernel $K=ZZ^{\top}$ (jitter $10^{-6}$ on the diagonal) by the standard fast greedy MAP procedure with rank-one Cholesky updates, selecting $\arg\max_c\log d_c^2$ for the pure variant and $\arg\max_c\left[\log d_c^2+2\log\hat
m(c)\right]$ for the count-quality variant, where $d_c^2$ is the residual variance of $c$ given $S_t$. Facility location greedily maximizes $F(S)=\sum_{c'}\max_{s\in S}\kappa(z_{c'},z_s)$ over the whole candidate pool. The $k$-means baseline is not sequential: for each budget it runs $k$-means with $k=B$ and $4$ restarts and acquires the nearest candidate to each centroid, skipping candidates already taken. The uncertainty--diversity score is
\[
a_{\mathrm{ud}}(c\mid S_t)
=
\tfrac12\,\mathrm{pr}\!\left[\hat\sigma(c)\right]
+
\tfrac12\,\mathrm{pr}\!\left[\max\!\left(0,1-\bar\kappa_3(c,S_t)\right)\right],
\]
where $\hat\sigma(c)$ is the standard deviation of $\hat m(c)$ over five bootstrap refits of the ridge on the revealed observations and $\mathrm{pr}[\cdot]$ is the percentile rank over candidates. We also include the previous
redundancy-discounted score
\[
a_{\mathrm{disc}}(c\mid S_t)
=
\hat m(c)\max\!\left(0,1-\bar\kappa_3(c,S_t)\right)
\]
as an ablation, $\bar\kappa_3$ being the mean of the three largest similarities of $c$ to the acquired set $S_t$.


\paragraph{Coverage magnitude versus identity.}
Let $R_{qc}=1$ when candidate $c$ resolves query $q$. Candidate features predict aggregate coverage magnitude more readily than the identities of the queries covered. The out-of-fold set predictor is a multi-output ridge ($\lambda=5$) that maps a $24$-dimensional PCA of the mean-centred candidate representation, with an intercept, to the candidate's full binary coverage column $R_{\cdot c}$; acquisition is then greedy marginal coverage on the predicted columns. Predictions are strictly out of fold under a five-fold split of the candidates, but every fold is fit on the true coverage columns of the other candidates in the same pool, so the procedure is reported only as a privileged offline comparison and not as a deployable policy. It resolves $189.1$ queries, whereas oracle marginal coverage using the full true matrix resolves $271.9$.

The gap is consistent with the high effective rank of $R$: its top $10$, $40$, and $80$ singular components explain only $32\%$, $61\%$, and $79\%$ of the uncentred energy. A rank-$40$ reconstruction of the true matrix resolves $228.8$ queries. Thus, aggregate yield is transferable, but query-set identity remains high-dimensional.

\section{Additional Robustness Checks}
\label{app:negatives}

\subsection{Stage-1 Design Parameters}
\label{app:neg-rep}

Table~\ref{tab:sensitivity} varies the two Stage-1 design parameters that could plausibly have been tuned in the method's favour. The dual retriever leads the structure-only model at every match threshold $\tau$ and peak budget $K$, and dual hit@10 varies by only $0.013$ across $K{=}8$--$20$. Note that $\tau$ changes the task: at $\tau{=}0.4$ there are $18.5$ positives per query, which raises every hit@$k$, so the threshold rows are not comparable with each other.

\begin{table}[t]
\centering
\setlength{\tabcolsep}{1mm}
\begin{tabular}{lccc}
\toprule
Sensitivity setting & (pos/query) & struct hit@10 & dual hit@10 \\
\midrule
Match threshold $\tau{=}0.4$      & 18.5 & 0.549 & 0.655 \\
$\tau{=}0.5$ (default)            & 7.2  & 0.411 & 0.493 \\
$\tau{=}0.6$                      & 3.7  & 0.288 & 0.362 \\
\midrule
Peak budget $K{=}8$              & --- & 0.409 & 0.488 \\
$K{=}12$ (default)               & --- & 0.411 & 0.493 \\
$K{=}16$                         & --- & 0.404 & 0.496 \\
$K{=}20$                         & --- & 0.386 & 0.501 \\
\bottomrule
\end{tabular}
\caption{Stage-1 retrieval sensitivity on held-out $V_R$ to the match threshold $\tau$ and the
peak budget $K$.}
\label{tab:sensitivity}
\end{table}

\subsection{Stage-1 Fusion and Encoder Ablations}
\label{app:neg-arch}

Table~\ref{tab:stage1arch} complements the controlled attribution study of the main text (Table~3) with architecture choices for the Stage-1 retriever. It is a component study in which every row is retrained over four seeds and scored on the validation split, whereas the main-text retrieval tables are evaluated on held-out test splits, so absolute values are not directly comparable across them.
Adding the vibrational view to the structure-only retriever improves hit@10 from $0.413$ to $0.457$ and hit@20 from $0.546$ to $0.584$. The deployed score-level fusion performs similarly to feature-level concatenation with symmetric supervision ($0.457$ vs.\ $0.458$ hit@10), so the gain comes from the vibrational view rather than from the fusion or supervision variant. Projection-head training and end-to-end fine-tuning achieve similar validation ROC-AUC ($0.763$ vs.\ $0.764$), while the tested per-atom source-attention encoder underperforms the hand-crafted descriptor at hit@10 ($0.436$ vs.\ $0.464$). Thus, the tested capacity increases alone are insufficient.

\begin{table}[t]
\centering
\setlength{\tabcolsep}{1mm}
{\small
\begin{tabular}{lccc}
\toprule
Stage-1 retriever design & hit@5 & hit@10 & hit@20 \\
\midrule
\multicolumn{4}{@{}l}{\emph{(a) Which candidate views, and how fused?} }\\
structure only                                   & 0.260 & 0.413 & 0.546 \\
\quad + vib.\ (score-add, q$\to$c; deployed) & 0.300 & 0.457 & 0.584 \\
\quad + vib.\ (score-add, bidir)                & 0.312 & 0.443 & 0.574 \\
\quad + vib.\ (concat)                          & 0.312 & 0.454 & 0.584 \\
\quad + vib.\ (concat, bidir)                   & \textbf{0.320} & \textbf{0.458} & \textbf{0.601} \\
\midrule
\multicolumn{4}{@{}l}{\emph{(b) Can a higher-capacity vibrational encoder beat it?}}\\
hand-crafted descriptor                          & 0.332 & \textbf{0.464} & 0.602 \\
\quad per-atom source-attention                  & 0.306 & 0.436 & 0.584 \\
\quad + descriptor as global token               & 0.332 & 0.454 & \textbf{0.610} \\
\bottomrule
\end{tabular}}
\caption{Stage-1 component study on the validation split (four seeds): \emph{(a)} candidate
views, fusion, and symmetric supervision; \emph{(b)} hand-crafted versus higher-capacity
vibrational encoders.}
\label{tab:stage1arch}
\end{table}

\subsection{Capacity and Locality Robustness}
\label{app:neg-capacity}

Sweeping the structure$\to$peak retriever from $25.7$K to $3.94$M parameters improves held-out ROC-AUC by only $0.012$, and increasing the training set from $10\%$ to $100\%$ shows the same diminishing return, the final quarter contributing $0.008$. 
Together with Appendix~\ref{app:neg-arch}, where head-only training matches end-to-end fine-tuning and a higher-capacity per-atom source-attention encoder does not beat the fixed descriptor, this indicates that the saturation near ROC-AUC $0.76$ is not explained by the tested capacity or training-set size. These are model-selection numbers for that sweep and not the same measurement as the main text's $0.54\to0.76$ separability figures, which score candidate-level match separability on the calibration pool.

We also tested several locality-based reranking, graph-propagation, anchor-routing, and RL navigation variants. Under matched evaluation protocols none yielded a consistent improvement over the one-shot cross-modal retriever without additional DFT observations; their settings and results are in the code archive.

\begin{table}[t]
\centering
\setlength{\tabcolsep}{1mm}
{\small
\begin{tabular}{lcccc}
\toprule
Definition & pos/q & SPADE & Self-pos. & Random \\
\midrule
Default ($\tau{=}0.5$)      & 6.9  & \textbf{0.459} & 0.373 & 0.131 \\
$\tau{=}0.4$                & 16.3 & \textbf{0.600} & 0.511 & 0.268 \\
$\tau{=}0.6$                & 3.7  & \textbf{0.340} & 0.293 & 0.073 \\
Tolerance $\times0.5$       & 2.9  & \textbf{0.244} & 0.212 & 0.059 \\
Tolerance $\times1.5$       & 12.6 & \textbf{0.586} & 0.482 & 0.215 \\
$\kappa{=}0.25$             & 2.9  & \textbf{0.241} & 0.214 & 0.059 \\
$\kappa{=}1.0$              & 16.1 & \textbf{0.618} & 0.520 & 0.260 \\
Hard matching               & 39.2 & \textbf{0.814} & 0.739 & 0.496 \\
\bottomrule
\end{tabular}}
\caption{Retrieval hit@10 under alternative match criteria, with each retriever retrained on the
positives of that criterion (five split seeds). pos/q: mean positives per answerable query.}
\label{tab:criterion-retrieval}
\end{table}

\begin{table*}[t]
\centering
\setlength{\tabcolsep}{1.5mm}
{\small
\begin{tabular}{lccccc}
\toprule
Definition & pos/q & answerable & hit@10 (random) & B1@200: SPADE / RR / static & B1@1000: SPADE / RR / static \\
\midrule
Default (frequency-dependent $\delta$, $\kappa{=}0.5$) & 6.9  & 70\% & 0.459 (0.131) & \textbf{35.6} / 18.4 / 15.8 & \textbf{95.0} / 65.6 / 73.2 \\
Flat tolerance $10$~cm$^{-1}$                          & 4.3  & 64\% & 0.343 (0.085) & \textbf{14.2} / 9.6 / 8.8   & \textbf{55.8} / 36.8 / 41.0 \\
Flat tolerance $20$~cm$^{-1}$                          & 13.1 & 88\% & 0.619 (0.227) & \textbf{55.2} / 28.6 / 33.4 & \textbf{164.8} / 132.8 / 141.6 \\
Weak peaks removed                                     & 6.3  & 79\% & 0.332 (0.121) & \textbf{23.4} / 9.6 / 22.8  & \textbf{75.4} / 45.8 / 69.4 \\
Weak peaks optional                                    & 17.8 & 97\% & 0.568 (0.288) & \textbf{37.8} / 26.8 / 28.8 & \textbf{120.8} / 118.0 / 113.2 \\
\bottomrule
\end{tabular}}
\caption{Retrieval and B1 discovery under alternative match criteria (five split seeds; every row retrained on its own positives). B1 entries are \#resolved@$B$ for the learned allocator, round-robin (RR), and the static global prior. Predicted-count greedy improves over random shared-cache acquisition at $B{=}25$ by $+34\%$, $+40\%$, $+11\%$, $+28\%$, and $+5\%$ for the five rows, respectively, in five of five splits for each.}
\label{tab:criterion-discovery}
\end{table*}

\subsection{Sensitivity to the Match Criterion}
\label{app:neg-criterion}

Our main experiments use the default soft peak-F1 criterion of Appendix~\ref{app:softf1} ($\tau{=}0.5$, frequency-dependent tolerance $\delta(\nu)$, $\kappa{=}0.5$). Here we change the criterion itself. For every definition, including the default, the positives are recomputed from that definition, the Stage-1 retriever is retrained on them, the B1 value model is refitted on validation rollouts with the same labels, and all metrics are evaluated with the same definition. Results are averaged over five held-out split seeds. Because every row is retrained in this way, the default row (hit@10 $0.459$) differs slightly from the standard retriever (hit@10 $0.454$) used elsewhere in the appendix; comparisons should be made within each table.

\paragraph{Retrieval.} Table~\ref{tab:criterion-retrieval} varies the F1 threshold $\tau$, the tolerance scale, the Gaussian width $\kappa$, and hard matching, and compares SPADE with a retriever of identical architecture trained with standard self-positive InfoNCE. SPADE outperforms the self-positive baseline under all eight definitions, in all five splits for six definitions and in three and four of five splits for the two strictest ones (tolerance $\times0.5$ and $\kappa{=}0.25$).

\paragraph{Retrieval and budgeted discovery.} Table~\ref{tab:criterion-discovery} additionally evaluates both discovery settings under four criteria that change the treatment of frequency and of weak peaks: a frequency-independent tolerance of $10$ or $20$~cm$^{-1}$ in place of $\delta(\nu)$; removing weak peaks (relative prominence below $10\%$ of the spectrum maximum, about $40\%$ of all peaks) before matching; and keeping weak peaks but not penalizing them when unmatched. Absolute performance changes with the criterion, because each criterion changes the number of positives per query and the fraction of answerable queries. Across all definitions, retrieval stays well above random screening, the learned allocator resolves more queries than both round-robin and the static global prior at $B{=}200$ and $B{=}1000$, and predicted-count greedy improves over random shared-cache acquisition at $B{=}25$ in all five splits. Under lenient definitions most queries are answerable by many candidates, so shared-cache coverage saturates sooner and the B2 gain is concentrated at small budgets.

\subsection{Operational Robustness of Budgeted Discovery}
\label{app:neg-operational}

We next vary the operating conditions of the two discovery settings while keeping the match criterion at its default. Except for the family-held-out experiments, the Stage-1 retriever and the B1 value model are trained on the natural training and validation distributions and applied unchanged across conditions. B2 results use ten held-out split seeds and B1 results use five; this is the standard B2 setting, so its default row differs from the criterion study above, which uses five seeds and criterion-specific retraining.

\begin{table}[t]
\centering
\setlength{\tabcolsep}{1mm}
{\small
\begin{tabular}{lccc}
\toprule
B2 gain over random & $B{=}25$ & $B{=}50$ & $B{=}100$ \\
\midrule
Default (480 candidates)   & $+42\%$ & $+26\%$ & $+8\%$ \\
Candidate pool 240         & $+38\%$ & $+24\%$ & $+10\%$ \\
60 queries                 & $+26\%$ & $+22\%$ & $+11\%$ \\
120 queries                & $+39\%$ & $+24\%$ & $+10\%$ \\
240 queries                & $+41\%$ & $+25\%$ & $+9\%$ \\
Easy-only queries          & $+46\%$ & $+28\%$ & $+9\%$ \\
Hard-only queries          & $+26\%$ & $+23\%$ & $+22\%$ \\
TMD held out of training   & $+37\%$ & $+26\%$ & $+10\%$ \\
Halides held out of training & $+35\%$ & $+25\%$ & $+10\%$ \\
\bottomrule
\end{tabular}}
\caption{Gain of predicted-count greedy over random shared-cache acquisition in \#resolved@$B$
under changed operating conditions (ten split seeds).}
\label{tab:operational-b2}
\end{table}

\begin{table}[t]
\centering
\setlength{\tabcolsep}{1.2mm}
{\small
\begin{tabular}{lccc}
\toprule
B1 ratio to best static & $B{=}50$ & $B{=}200$ & $B{=}1000$ \\
\midrule
All queries              & $3.0\times$ & $2.1\times$ & $1.3\times$ \\
$25\%$ of queries        & $1.8\times$ & $1.4\times$ & $1.1\times$ \\
$50\%$ of queries        & $2.7\times$ & $1.7\times$ & $1.2\times$ \\
$50\%$ answerable        & $2.6\times$ & $2.0\times$ & $1.4\times$ \\
$90\%$ answerable        & $2.0\times$ & $1.5\times$ & $1.1\times$ \\
\bottomrule
\end{tabular}}
\caption{Ratio of queries resolved by the learned allocator to the better of round-robin and the static global prior under changed query sets (five split seeds; the learned allocator wins in five of five splits in every cell).}
\label{tab:operational-b1}
\end{table}

\paragraph{Shared-cache acquisition (B2).} Table~\ref{tab:operational-b2} reports the gain of predicted-count greedy over random acquisition when the candidate pool is halved, when only a subset of queries is issued, when the query set contains only easy queries (at least six valid matches) or only hard queries (at most three), and when all materials of one chemistry family are excluded from retriever training and issued only as test queries. The gain persists under every condition at $B\le100$, and holding a family out of training gives nearly the same gain as a retriever trained with that family included. Gains shrink as the budget approaches full coverage, where the oracle also saturates.

The coverage predictor becomes informative after a few revealed spectra. In the default condition, the Spearman correlation between predicted and true coverage of the unrevealed candidates is $0.46$, $0.42$, $0.39$, and $0.41$ after $10$, $25$, $50$, and $100$ revealed spectra, and the recall of the true top-$10\%$ candidates among the predicted top $10\%$ is $0.26$--$0.32$, against $0.10$ for random selection. When the query family is held out of training, the correlation is $0.31$--$0.36$.

\paragraph{Query allocation (B1).} Table~\ref{tab:operational-b1} compares the learned allocator with the better of round-robin and the static global prior when only $25\%$ or $50\%$ of the queries are issued, and when the fraction of answerable queries is changed to $50\%$ or $90\%$ by subsampling answerable or unanswerable queries, respectively. The learned allocator wins in all five splits under every condition and budget shown. Its advantage is largest at small budgets and when many queries lack a valid match.

\end{document}